\documentclass[11pt]{article}

\usepackage[T1]{fontenc}
\usepackage{verbatim}
\usepackage{amsmath,amsthm}
\usepackage{xspace}
\usepackage{pifont}
\usepackage{amssymb}
\usepackage{dsfont}
\usepackage{makeidx}
\usepackage{mathrsfs}
\usepackage{xcolor, colortbl}
\usepackage{subcaption}
\usepackage[numbers]{natbib}
\usepackage{enumitem}
\usepackage{needspace}
\usepackage{afterpage}
\usepackage{mathtools}
\usepackage{booktabs,tabularx} 
\usepackage{graphics}
\usepackage[export]{adjustbox}
\usepackage{tcolorbox}
\usepackage{authblk}
\usepackage[normalem]{ulem}
\usepackage{xurl} 
\usepackage[colorlinks,citecolor=blue,urlcolor=blue]{hyperref}
\mathtoolsset{showonlyrefs}
\usepackage{centernot}
\usepackage{algorithm}
\usepackage{algpseudocode}
\usepackage{tikz}
\usetikzlibrary{arrows.meta,calc,positioning,fit}

\def\eps{\varepsilon}

\def\supp{\textrm{supp}}

\def\P{\mathbb{P}}
\def\E{{\mathbb{E}}}

\newcommand{\bd}{\begin{displaymath}}
\newcommand{\ed}{\end{displaymath}}
\newcommand{\be}{\begin{equation}}
\newcommand{\ee}{\end{equation}}
\newcommand{\bq}{\begin{eqnarray}}
\newcommand{\eq}{\end{eqnarray}}
\newcommand{\bn}{\begin{eqnarray*}}
\newcommand{\en}{\end{eqnarray*}}

\makeatletter
\renewcommand{\ALG@name}{Algorithm}
\makeatother

\newtheorem{theorem}{Theorem}[section]
\newtheorem{lemma}[theorem]{Lemma}
\newtheorem{proposition}[theorem]{Proposition}

\newtheorem{remark}[theorem]{Remark}

\newtheorem{definition}[theorem]{Definition}
\newtheorem{assumption}[theorem]{Assumption}
\numberwithin{equation}{section}
\newcommand{\Pp}{\mathbb P}
\newcommand{\TV}{d_{\mathrm{TV}}}
\newcommand{\ket}[1]{\lvert#1\rangle}

\hypersetup{pdftitle={Quantum Algorithms for Feynman-Kac Functionals},pdfauthor={Eyal Neuman},pdfsubject={Quantum estimation and continuous-time derivative pricing}}

\title{Quantum Estimation of Feynman--Kac Functionals}
\author[]{Eyal Neuman}
\affil[]{Department of Mathematics, Imperial College London}

\date{16 October 2026}

\begin{document}

\maketitle

\begin{abstract}
We develop quantum algorithms for estimating normalized Feynman--Kac
functionals of finite-state Markov chains when the normalizing constant
is unknown. We derive an estimator that achieves an error of $\eps$
using $\widetilde O(\eps^{-1})$ quantum queries, compared with the
$O(\eps^{-2})$ samples required by classical self-normalized importance
sampling. For an explicit family of one-step chains, we remove the
logarithmic factors from the quantum upper bound and prove matching
lower bounds, establishing optimal query complexities of
$\Theta(\eps^{-1})$ for quantum algorithms and $\Theta(\eps^{-2})$
for randomized classical algorithms.
As a financial application, we combine quantum mean estimation with
conditional Gaussian integration and multilevel Monte Carlo to price
arithmetic Asian call options in the normal SABR model. For a pricing
error of $\eps$, the quantum algorithm uses $\widetilde O(\eps^{-1})$
gates, compared with $\widetilde O(\eps^{-2})$ operations for the
corresponding classical multilevel algorithm.
\end{abstract}

\begin{description}
\item[Mathematics Subject Classification (2020):] 68Q12, 65C05, 60H35, 91G60.
\item[Keywords:] quantum algorithms, Feynman--Kac functionals, quantum mean estimator, importance sampling, option pricing
\end{description}


\section{Introduction}\label{sec:introduction}
The Feynman--Kac formula is a fundamental result in stochastic analysis.
It reveals a surprising connection between solutions of parabolic partial
differential equations and expectations of weighted functionals of
stochastic processes. This connection is central to mathematical finance,
where solutions of pricing equations can be expressed as expectations of
discounted payoffs under a risk-neutral measure. This representation
provides a basis for Monte Carlo methods for pricing derivatives
(see, e.g., Karatzas and Shreve~\cite{KaratzasShreve1991} and
Shreve~\cite{Shreve2004}).

The Feynman--Kac formula also plays a prominent role in nonlinear
filtering and Bayesian inference, where likelihood weights update a
reference probability law to account for observed data, and in statistical
mechanics, where exponential weights determined by the energy define
Gibbs distributions. These weighted laws are often specified only up to
a normalizing constant. Particle methods and importance sampling are
classical approaches to approximating expectations under such laws
(see Del Moral~\cite{DelMoral2004} and Agapiou et al.~\cite{AgapiouEtAl2017}).
The common computational challenge is to estimate these expectations
accurately while controlling the cost of generating sample paths and
evaluating the weights and functionals of interest.

To state the connection between parabolic equations and diffusion
processes precisely, let $X$ satisfy the one-dimensional stochastic
differential equation
\begin{equation}\label{eq:intro-sde}
 dX_s = b(s,X_s)\,ds + \sigma(s,X_s)\,dB_s,
\end{equation}
where $B$ is a standard Brownian motion, $b$ is the drift coefficient,
and $\sigma$ is the diffusion coefficient. For a running potential $V$ and a terminal payoff $h$, define the function
\be \label{f-k-c} 
 u(t,x)=\E_{t,x}\!\left[
 e^{-\int_t^\tau V(s,X_s)\,ds}h(X_\tau)\right], 
\ee
where $\E_{t,x}$ denotes expectation for the process in \eqref{eq:intro-sde} starting from
$x$ at time $t$, and $\tau>t$ is the terminal time. Under suitable regularity and integrability assumptions, $u$ solves the backward parabolic equation
\be \label{pde}
 \partial_t u+b\partial_x u
 +\tfrac12\sigma^2\partial_{xx}u
 -Vu=0,
\ee
for $0\le t<\tau$ and $x\in\mathbb R$, with terminal condition
$u(\tau,x)=h(x)$. In the pricing interpretation, the expectation
is taken under a risk-neutral measure, $V$ represents the short interest
rate, and the exponential factor discounts the terminal payoff.
For a path-dependent claim, the payoff in the expectation is a
functional of the trajectory; see, e.g., \cite[Section~6.6]{Shreve2004}.

This work focuses on the discrete-time analogue of the Feynman--Kac
formula. Fix an integer time horizon $T\ge1$ and let $(X_k)_{k=0}^T$ be a Markov chain on a finite state space
$\chi$. For each step $k$, let
$G_k$ be a nonnegative weight function and set
$W=\prod_{k=0}^{T-1}G_k(X_k)$. For a bounded path functional
$F$, define the unnormalized
Feynman--Kac expectation by
\begin{equation}\label{eq:target}
 \gamma_T(F)=\E\!\left[F(X_0,\ldots,X_T)\,W\right].
\end{equation}

 For a chain approximating the diffusion~\eqref{eq:intro-sde} on a grid
$t=t_0<\cdots<t_T=\tau$, take $X_0=x$, $F=h(X_T)$ and
$G_k(y)=\exp[-(t_{k+1}-t_k)V(t_k,y)]$.
The discrete analogue of $u(t,x)$ is therefore $\gamma_T(F)$. The drift $b$ and diffusion coefficient $\sigma$ in
\eqref{eq:intro-sde} enter through the transition probabilities
of the approximating chain; they need not be constant.

When $Z=\E[W]>0$, dividing by $Z$ gives the expectation of $F$
under the reweighted path law,
\begin{equation}\label{norm-fc}
 \eta_T(F)=\frac{\gamma_T(F)}{Z}
          =\frac{\E[FW]}{\E[W]}.
\end{equation}
For example, when $W$ is the likelihood of the observed data,
$\eta_T(F)$ is the posterior mean of $F$. Multiplying all weights
by the same positive constant leaves this ratio unchanged. We study
the cost of estimating $\eta_T(F)$ when $Z$ is unknown, using
classical self-normalized importance sampling as a benchmark
\cite{AgapiouEtAl2017}.

In statistical mechanics, exponential energy weights give a classical
Gibbs law, and $Z$ in \eqref{norm-fc} is its partition function.
The analogous problem for quantum Gibbs states is to estimate the
expectation of an observable. Approaches include thermal
shadows~\cite{CoopmansKikuchiBenedetti2023} and coherent Gibbs-state
preparation~\cite{LengJiangLin2026}. Such expectations also enter the
training of quantum Boltzmann machines~\cite{CoopmansBenedetti2024}.

We use quantum mean estimation to approximate the normalized functional
$\eta_T(F)$ in \eqref{norm-fc} for a given reference law and weight
function. The simplest case is the mean of an indicator, which equals
the probability of the corresponding event. When a quantum circuit
encodes this event as a measurement outcome, the amplitude estimation
algorithm of Brassard et al.~\cite{BHMT2002} estimates its probability
to additive error $\eps$ using $O(\eps^{-1})$ calls to the circuit and
its inverse at fixed confidence. The classical empirical average requires
order $\eps^{-2}$ independent samples in the worst case.
For real-valued random variables, Montanaro~\cite{Montanaro2015}
used amplitude estimation to estimate the mean given an upper bound
on the variance. For a positive mean, Hamoudi and
Magniez~\cite{HamoudiMagniez2019} bound the cost of achieving a
prescribed relative error in terms of the ratio of the standard
deviation to the mean. Hamoudi~\cite{Hamoudi2021} developed a quantum
sub-Gaussian mean estimator for random variables of unknown variance.
At a fixed query budget and confidence level, its additive error bound
is proportional to the standard deviation.


In work more closely related to ours, Kwas~\cite{Kwas2004} studied
unnormalized Feynman--Kac functionals under Wiener measure,
corresponding to $b=0$ and $\sigma=1$ in the one-dimensional setting
of \eqref{eq:intro-sde}. The terminal payoffs and potentials in
\eqref{f-k-c} belong to prescribed function classes that admit uniform
approximation by finite linear combinations of fixed functions, with
a bound on the approximation cost. He used quantum summation to derive
upper bounds on the query complexity and established nearly matching
lower bounds for specific function classes. The rates depend on the
cost of uniform approximation in the class.

Alghassi et al.~\cite{Alghassi2022} developed a variational PDE
approach to Feynman--Kac expectations for diffusions with variable
coefficients. They represent the discretized solution of the
associated PDE \eqref{pde} by a scaled parametrized quantum state,
evolved using McLachlan's variational principle, with amplitude
estimation for readout. They provide circuit and readout complexity
estimates, but their analysis sets aside the variational
approximation error and does not establish complexity lower bounds.
Their examples include Asian calls, whose payoff depends on the average
price over the life of the option.  

We consider general finite-state Markov chains and arbitrary bounded
path functionals. We impose no smoothness or uniform approximation
assumptions on the payoff. Like Kwas~\cite{Kwas2004}, we use quantum
mean estimation. Kwas expands the Feynman--Kac functional into a series
of weighted integrals, constructs deterministic approximations that are
uniformly accurate for each integrand, and applies quantum summation to
the residuals. Our algorithm works directly with weighted Markov
trajectories. Given an upper bound on the relative second moment of the
weights, we estimate two positive means to prescribed relative accuracy
and thereby control the error in their ratio.

Allowing path-dependent payoffs is particularly useful in derivative
pricing. Finite-state Markov chains can approximate diffusions of the
form \eqref{eq:intro-sde}, and our framework allows the payoff to depend
on the entire price trajectory. To bound the error in a continuous-time
price, we must also control the time discretization error.
An et al.~\cite{AnEtAl2021} developed quantum multilevel Monte Carlo
methods that account for this error. Herman et al.~\cite{HermanEtAl2026}
derived gate complexity bounds for financial models, including
multidimensional systems with pairwise correlations. For a continuously
monitored arithmetic Asian call in the normal SABR model, we combine
quantum multilevel Monte Carlo with conditional pricing
\cite{KuklinskiTyloo2016,AlosNualartPravosud2025} to bound the number
of quantum gates required to achieve a prescribed pricing accuracy.

Our main results give complexity bounds for estimating normalized
Feynman--Kac expectations for finite-state Markov chains and for pricing
arithmetic Asian calls in the normal SABR model.

We derive a quantum algorithm for estimating the normalized expectation
$\eta_T(F)$ in \eqref{norm-fc} when the normalizing constant
$Z=\E[W]$ is unknown. Let $f$ denote the payoff $F$ after affine
rescaling to $[0,1]$, and let $\delta$ denote the target additive
accuracy for $\eta_T(f)$. Given a known upper bound
$K_2\ge\kappa_2:=\E[W^2]/Z^2$ and under the stated circuit
assumptions, Theorem~\ref{thm:secondmoment} and
Proposition~\ref{prop:IS} give the following bounds at fixed confidence
for the quantum algorithm and classical self-normalized importance
sampling, respectively,
\begin{equation}\label{q-bnd}
 \widetilde O\!\left(\frac{\sqrt{K_2}}{\delta}\right)
 \quad\text{quantum circuit calls},\qquad
 O\!\left(\frac{K_2}{\delta^2}\right)
 \quad\text{classical samples}.
\end{equation}
Here $\widetilde O$ suppresses logarithmic factors.

The quantum algorithm coherently prepares a superposition of paths
under the reference law $\Pp$. Given a known upper bound $B>0$ on $W$,
it computes the rescaled weight $\alpha=W/B$ and evaluates
\[
 Y_0=\alpha,\qquad Y_1=\alpha(1+f).
\]
Writing $\mu_j=\E[Y_j]$ for $j=0,1$, we obtain from
\eqref{norm-fc} that
\[
 \frac{\mu_1}{\mu_0}-1
 =\frac{\E[Wf]}{\E[W]}
 =\eta_T(f).
\]
The shift by $1$ ensures that $\mu_0\le\mu_1\le2\mu_0$, even when
$\eta_T(f)$ is small. Thus relative estimates of both means with
accuracy proportional to $\delta$ yield an additive error of order
$\delta$ in $\eta_T(f)$. The bound $K_2$ controls the relative variance
of each $Y_j$, allowing us to apply Hamoudi's quantum mean estimator
and obtain \eqref{q-bnd} without knowing $Z$.


We next derive the sharpness of our complexity bounds under a common oracle model.
Theorem~\ref{thm:oracle-separation} and
Proposition~\ref{prop:marker-classical-optimality} provide an explicit
one-step Feynman--Kac family with strictly positive weights for which
the optimal quantum and randomized classical query complexities are
$\Theta(\sqrt{K_2}/\delta)$ and $\Theta(K_2/\delta^2)$. The classical lower bound holds for every randomized algorithm
using the specified value oracle, including adaptive algorithms.
Together with the quantum bounds, it establishes a quadratic
separation in query complexity for this explicit family and shows
that the general estimation bounds in \eqref{q-bnd} are optimal up to logarithmic
factors.

As a financial application, Theorem~\ref{thm:published-sabr} gives a
quantum algorithm for pricing an uncapped, continuously monitored
arithmetic Asian call in the normal SABR model. Including the running
price integral in the state gives a Feynman--Kac representation of the
option price as the expected discounted payoff. Once the volatility
path is fixed, the expected payoff depends on just two integrals of
that path. We approximate these integrals on successively finer time
grids and bound the resulting pricing error uniformly over all
correlations $\rho\in[-1,1]$, including $\rho=\pm1$.

We combine this conditional pricing formula with quantum multilevel
Monte Carlo. For fixed model parameters and confidence level, the
algorithm estimates the price to additive accuracy $\eps$ using
$\widetilde O(\eps^{-1})$ quantum gates. This bound accounts for time
discretization, finite-precision arithmetic, and the cost of evaluating
the payoff on a quantum circuit. The corresponding classical multilevel
Monte Carlo algorithm uses $\widetilde O(\eps^{-2})$ classical operations.

\paragraph{Organisation of the paper:} Section~\ref{sec:framework} introduces the model and coherent input
operations. Sections~\ref{sec:main-results} and
\ref{sec:financial-applications} state the estimation and pricing
results, respectively. Sections~\ref{sec:estimation}--\ref{app:finance} contain the proofs of the main results, with the multilevel construction and the normal SABR estimates in Section~\ref{app:finance}.

\section{Model Setup}\label{sec:framework}
In this section we present essential definitions for Feynman--Kac
functionals and the coherent operations needed for the quantum algorithms.  

\subsection{Feynman--Kac Functionals}
Let $\chi$ be a finite state space of cardinality $N\ge2$, let $T\ge1$ be an integer time horizon, and let $(P_t)_{0\le t<T}$ be a family of row-stochastic matrices representing a Markov chain on $\chi$. Let $\mu:\chi\to[0,1]$ be its initial probability distribution. Write $\Omega=\chi^{T+1}$ for the path space and define the Markov path law for $x=(x_0,\ldots,x_T)\in\Omega$ by 
\begin{equation}\label{eq:reference-path-law}
 \Pp(x)=\mu(x_0)\prod_{t=0}^{T-1}P_t(x_t,x_{t+1}).
\end{equation}
For each $0\le t<T$, let $g_t:\chi\to\mathbb R$ be a given
real-valued potential and define
\be \label{r1}
 G_t(i)=e^{-g_t(i)},\qquad
 W(x)=\prod_{t=0}^{T-1}G_t(x_t),\qquad x \in \Omega.
\ee
Throughout this paper we assume that 
\be \label{z-def} 
 0<Z:=\E_{\Pp}[W]<\infty,
\ee
so we can define the probability measure denoted by $\eta_T$ on $\chi^{T+1}$,
\begin{equation}\label{eq:weighted-path-law}
\eta_T(x)=\frac{\Pp(x)W(x)}{Z}, \quad x\in \Omega, 
\end{equation}
where $\E_{\Pp}$ denotes expectation under $\Pp$.  

Let $F:\Omega\to[L,U]$ be a bounded payoff function with known finite
bounds $L<U$. The normalized Feynman--Kac functional is defined by 
\begin{equation}\label{eq:normalized-functional}
\eta_T(F)=\sum_{x\in\Omega}\eta_T(x)F(x)
 =\frac{\E_{\Pp}[F W]}{Z}.
\end{equation}

Next we define the estimation objective of the algorithms discussed in this paper.  
\begin{definition}[Normalized estimation objective]\label{def:normalized-task}
Given an additive error tolerance $\eps\in(0,U-L)$ and an allowed
failure probability $\beta\in(0,1/2)$, the objective is to estimate the
normalized functional $\eta_T(F)$ for the path law $\Pp$, weight $W$,
and payoff $F$. The algorithm must return a classical
random output $\widehat V\in[L,U]$ satisfying
\[
 \Pr\{|\widehat V-\eta_T(F)|\le\eps\}\ge1-\beta.
\]
The algorithm is not given the
numerical value of $Z=\E_{\Pp}[W]$ or of the target $\eta_T(F)$. 
\end{definition}

 \subsection{Coherent Input Operations}
The quantum algorithms in this paper require unitary implementations of sampling and
payoff evaluation. To specify these inputs, encode each finite state by
a distinct computational basis label $\ket{x}$ in a register of qubits.
A register of $n$ qubits has basis
$\{\ket{x}:x\in\{0,1\}^n\}$; measuring a normalized state
$\sum_x a_x\ket{x}$ returns $x$ with probability $|a_x|^2$.
A unitary circuit $U$ has inverse $U^\dagger$, and a controlled use
applies $U$ conditional on a designated control qubit. Their
availability and costs form part of the input assumptions.

For a probability distribution $Q$ on $\mathcal X$, choose an
injective encoding of its elements into an $m$-qubit label register, where
$m=\lceil\log_2|\mathcal X|\rceil$. Coherent preparation is a supplied
unitary circuit $A_Q$ acting on this register and a fixed $w$-qubit
workspace. The preparation may leave auxiliary information in the
workspace, such as random seeds or intermediate arithmetic. We denote
its normalized state conditional on the output label $x$ by $\ket{r_x}$:
\begin{equation}\label{eq:coherent-preparation}
 A_Q\ket{0^{m+w}}
 =\sum_{x\in\mathcal X}\sqrt{Q(x)}\ket{x}\ket{r_x},
 \qquad
 \ket{r_x}\in(\mathbb C^2)^{\otimes w},\quad
 \langle r_x\mid r_x\rangle=1.
\end{equation}
Thus $A_Q$ is a unitary operator on a space of dimension $2^{m+w}$;
the displayed equation specifies its action on the all-zero input.
The workspace states $\ket{r_x}$ may depend on $x$ and need not be
orthogonal. If the preparation leaves no residual information in the
workspace, one may take $\ket{r_x}=\ket{0^w}$ for every $x$. Measuring the label register gives the law
$Q$, because the labels $\ket{x}$ are orthogonal and the workspace
states have unit norm. All $w$ workspace qubits are retained when
applying $A_Q^\dagger$.  

We introduce some normalised quantities which are essential for further definitions of the operators we use. 
Recall that $\mathbb{P}$ and $W$ were defined in \eqref{eq:reference-path-law} and \eqref{r1}, respectively. Choose a constant $0<B<\infty$ satisfying $W\le B$ on $\supp(\Pp)$, and define 
\begin{equation}\label{eq:degeneracy}
 \alpha=\frac{W}{B},\qquad z=\E_{\Pp}[\alpha]=\frac{Z}{B}.
\end{equation}
We rescale the payoff $F$ in \eqref{eq:normalized-functional} by its known range:
\begin{equation}\label{eq:payoff-rescaling}
 f(x)=\frac{F(x)-L}{R}\in[0,1],\qquad R=U-L.
\end{equation}

\begin{assumption}[Coherent path access]
\label{assum:rotation-access}
For the initial law $\mu$ and transition matrices $P_t$ in
\eqref{eq:reference-path-law}, assume fixed finite unitary circuits
and their adjoints implementing
\begin{equation}\label{eq:transition-unitaries}
 U_\mu\ket0=\sum_{i\in\chi}\sqrt{\mu(i)}\ket i,
 \qquad U_t\ket i\ket0=\ket i\sum_{j\in\chi}\sqrt{P_t(i,j)}\ket j, \quad i \in \chi, \, t=0,\ldots,T-1. 
\end{equation}
Their call costs, including inverse calls, are bounded by $c_\mu$ and $c_t$.
\end{assumption}

In the following lemma we prepare a Markov path as a state using the unitary operators from Assumption \ref{assum:rotation-access}. Recall that the path measure $\P$ was defined in \eqref{eq:reference-path-law}. 

\begin{lemma}[Coherent preparation of a Markov trajectory]
\label{lem:path-preparation}
For the displayed initial-state and transition circuits in
Assumption~\ref{assum:rotation-access} without retained workspace, let
$n_\chi=\lceil\log_2N\rceil$ and allocate $T+1$ state registers
of $n_\chi$ qubits each for a path. There is a unitary circuit $A_{\rm path}$ with cost $C_{\rm path}$
such that
\begin{equation}\label{eq:path}
 A_{\rm path}\ket{0^{(T+1)n_\chi}}
 =\sum_{x\in\Omega}\sqrt{\Pp(x)}\ket{x_0}\cdots\ket{x_T},
 \qquad C_{\rm path}\le c_\mu+\sum_{t<T}c_t.
\end{equation}
 \end{lemma}
 
 The proof of Lemma \ref{lem:path-preparation} is given in Section \ref{sec-pf-lem}.
 
 \begin{remark}[Retained workspace]
The path preparation circuit may leave intermediate
information in auxiliary registers. If these registers are retained,
the path preparation takes the form
\begin{equation}\label{eq:path-workspace}
 A_{\rm path}\ket{0^{(T+1)n_\chi+w}}
 =\sum_{x\in\Omega}\sqrt{\Pp(x)}\ket{x}\ket{r_x},
 \qquad \langle r_x\mid r_x\rangle=1,
\end{equation}
where $w$ is the total number of workspace qubits and $\ket{r_x}$
is their normalized state conditional on the path $x$.
Measuring the path register still returns $x$ with probability $\Pp(x)$.
To undo the preparation, both the path and auxiliary registers are
kept as part of the quantum state, without being measured or discarded.
Applying $A_{\rm path}^\dagger$ to the joint state in
\eqref{eq:path-workspace} then restores all these registers to their
initial all-zero state. The same cost bound applies,
provided $c_\mu$ and $c_t$ include operations on these registers.
\end{remark}

\section{Main Results}\label{sec:main-results}
 \label{sec:secondmoment}
Our first main result estimates normalized Feynman--Kac functionals
as in Definition~\ref{def:normalized-task}, using
$\widetilde O(\eps^{-1})$ calls to path-preparation and numerical
weight-payoff circuits, including their inverses, compared with
$O(\eps^{-2})$ classical samples. The result requires the
following assumption.

\begin{assumption}[Numerical access for mean estimation]
\label{assum:numerical-access}
A path-preparation circuit $A_{\rm path}$ and its adjoint are supplied,
with output as in \eqref{eq:path} or \eqref{eq:path-workspace}.
Reversible circuits evaluate finite numerical encodings of $\alpha(x)$
and $f(x)$ from \eqref{eq:degeneracy}--\eqref{eq:payoff-rescaling},
with all workspace retained for inversion.  
\end{assumption}

Numerical values are represented as binary rationals, with their formats
specified by the supplied circuits. In this query model the encoded
values are exact. Any bias from replacing different ideal inputs by
these values must be bounded separately.

Recall that $W$, $Z$ and $R$ were defined in \eqref{r1}, \eqref{z-def} and \eqref{eq:payoff-rescaling}. The estimation cost below is controlled by the relative second moment,
\begin{equation}\label{eq:relative-second-moment}
 \kappa_2=\frac{\E_{\Pp}[W^2]}{Z^2}.
\end{equation}

\begin{theorem} \label{thm:secondmoment}
 Let $K_2\ge1$ be a supplied upper bound satisfying 
$K_2\ge\kappa_2$. 
Under Assumption~\ref{assum:numerical-access}, for any $\eps\in(0,R)$
and $\beta\in(0,1/2)$, there is a quantum algorithm returning
$\widehat V\in[L,U]$ such that
$$\Pr(|\widehat V-\eta_T(F)|\le\eps)\ge1-\beta.$$
The total number of calls to $A_{\rm path}$, the numerical evaluation
circuits for $\alpha$ and $f$ in
Assumption~\ref{assum:numerical-access}, and their adjoints has the
deterministic upper bound
\begin{equation}\label{eq:K2-noscale}
 \widetilde O\!\left(\frac{R\sqrt{K_2}} \eps
                                    \log\frac2\beta\right).
\end{equation}
\end{theorem}
 
 \begin{remark}\label{rem:normalized-estimation-proof}
To estimate the normalized payoff without knowing $Z$,
Theorem~\ref{thm:secondmoment} uses the two means in the identity
\[
 1+\eta_T(f)=\frac{\E_{\Pp}[\alpha(1+f)]}{\E_{\Pp}[\alpha]}.
\]
Shifting $f$ by one gives $\alpha\le\alpha(1+f)\le2\alpha$, so the
standard deviation of each variable is at most $2\sqrt{K_2}$ times
its mean, even if $f$ vanishes on most paths. Hamoudi's quantum mean
estimator~\cite[Theorem~13 and Corollary~14]{Hamoudi2021} therefore
estimates both means to relative accuracy $\eps/(16R)$ within the
query bound~\eqref{eq:K2-noscale}. Since their ratio lies in $[1,2]$,
this suffices for additive error $\eps$ in $\eta_T(F)$ after rescaling (see \eqref{eq:payoff-recovery}).
\end{remark}

The following standard classical benchmark combines self-normalized
importance sampling with median confidence amplification.

\begin{proposition}[Classical benchmark]\label{prop:IS}
Let $K_2\ge\kappa_2$ be a known bound, with $\kappa_2$ defined
in~\eqref{eq:relative-second-moment}. For any $0<\eps<R$ and
$0<\beta<1/2$, there exists a classical estimator $\widehat V$ satisfying
$\Pr\bigl(|\widehat V-\eta_T(F)|\le\eps\bigr)\ge1-\beta$.
It requires $O\bigl(K_2R^2\eps^{-2}\log(2/\beta)\bigr)$
independently simulated trajectories from the Markov law
in \eqref{eq:reference-path-law}, with one evaluation of $W$ and $F$
per trajectory.
\end{proposition}
The proof of Proposition \ref{prop:IS} is given in Section~\ref{sec-pf-lem}.

\begin{remark}
Neither of the algorithms above requires the normalizing constant $Z$. At fixed failure
probability $\beta$, write $\delta=\eps/R$. The bounds become
\begin{equation}\label{eq:overview-secondmoment}
 \widetilde O(\sqrt{K_2}/\delta)
 \quad\text{quantum circuit calls},\qquad
 O(K_2/\delta^2)\quad\text{classical samples}.
\end{equation}
The leading quantum call bound is the square root of the classical
sample bound, up to logarithms. A runtime comparison must also include
setup, numerical precision and the cost per call.
\end{remark}

For the following one-step family,
Theorem~\ref{thm:oracle-separation} gives the sharp quantum query rate
$\Theta(R\sqrt{K_2}/\eps)$ at fixed confidence.

Let $K,D$ be positive integers and for any integer $n$ write $[n]=\{1,\ldots,n\}$.
Take $\chi=[K]\times[D]$, with $X_0$ uniform on $\chi$ and
$X_1=X_0$. View $\chi$ as a table with $K$ rows and $D$ columns.
Row $i$, called \emph{block $i$}, consists of the states
$(i,1),\ldots,(i,D)$. For each row $i$, fix a column $J_i\in[D]$
and a bit $b_i\in\{0,1\}$. These are arbitrary input parameters,
with no assumed probability distribution. They are not supplied
directly to the algorithm, which accesses them only through queries
to the table $v$ below.  
Set the entry at $(i,J_i)$ equal to $1+b_i$ and all other entries
in that row equal to zero. We call $(i,J_i)$ the \emph{marked entry}
of row $i$. Thus $v:\chi\to\{0,1,2\}$ is given by
\begin{equation}\label{eq:marker-table}
 v(i,j)=
 \begin{cases}
  1+b_i,&j=J_i,\\
  0,&j\ne J_i,
 \end{cases}
\end{equation}
Define the constants 
\begin{equation}\label{eq:marker-background}
 h_D=2^{-\lceil\log_2(4D)\rceil},\qquad
 c_D=1+(D-1)h_D\in[1,5/4].
\end{equation}
Let $-\infty <L<U< \infty$ and $R=U-L$. The one-step weight and payoff functions, as in \eqref{r1} and \eqref{eq:normalized-functional}, respectively, are given by 
\begin{equation}\label{eq:marker-model}
 \begin{aligned}
 G_0(i,j)&=h_D+(1-h_D)\mathbf1_{\{v(i,j)\ne0\}}, \\
 F(X_0,X_1)&=L+R\mathbf1_{\{v(X_1)=2\}}.
 \end{aligned}
\end{equation}
Here $v(X_1)$ means $v(i,j)$ when $X_1=(i,j)$.
By \eqref{eq:marker-table}, it equals $2$ precisely when
$j=J_i$ and $b_i=1$. Thus the payoff is $U$ at marked
entries carrying bit $1$, and $L$ elsewhere.
Marked paths receive weight $1$ and all other paths receive weight
$h_D>0$. Thus $g_0=-\log G_0$ is finite, as required in
\eqref{r1}, and the weights have exact finite binary encodings.

By \eqref{eq:marker-table}--\eqref{eq:marker-model}, each row has
total weight $c_D$. Since $X_0=X_1$ is uniform on $\chi$,
\eqref{eq:normalized-functional} gives
\begin{equation}\label{eq:marker-target}
 \eta_1(F)
 =\frac{Lc_DK+R\sum_{i=1}^K b_i}{c_DK}
 =L+\frac{R}{c_DK}\sum_{i=1}^K b_i.
\end{equation}

Assume that the algorithm knows $K,D,L,R$ and the reference law. It accesses
the unknown table through the quantum value oracle
\begin{equation}\label{eq:marker-oracle}
 O_v\ket{i,j,a}
 =\ket{i,j,a\mathbin\oplus\operatorname{enc}(v(i,j))},
\end{equation}
where $\ket{i,j,a}$ consists of a row register, a column register
and a two-qubit answer register $a\in\{0,1\}^2$.
The encoding is $\operatorname{enc}(0)=00$,
$\operatorname{enc}(1)=01$ and $\operatorname{enc}(2)=10$,
and $\oplus$ denotes bitwise addition modulo two.
Thus, with the answer register initialized to $00$, one call to
$O_v$ writes the encoded table value $v(i,j)$ into that register
while leaving the address $(i,j)$ unchanged. The same operation
acts linearly on superpositions of addresses, allowing coherent
queries to the table. Applying $O_v$ twice restores the answer
register, so $O_v^{-1}=O_v$. For this family, $Z=c_D/D$ and
$\kappa_2\le D$, so throughout the following quantum and classical
query bounds we take $K_2=D$ (Lemma~\ref{lem:marker-moments}).
\begin{theorem} 
\label{thm:oracle-separation}
Let $0<\delta=\eps/R\le1/40$ and $K\ge4\delta^{-2}$.
Suppose the algorithm accesses $v$ only through $O_v$ in
\eqref{eq:marker-oracle}. Let $Q_{K,D}(\delta)$ be the smallest
number of calls to $O_v$ sufficient on every run for a quantum
algorithm to estimate \eqref{eq:marker-target} by $\widehat V\in[L,U]$ with
$\Pr\bigl(|\widehat V-\eta_1(F)|\le\eps\bigr)\ge2/3$ on every table in the family. Then
\begin{equation}\label{eq:optimal-oracle}
 Q_{K,D}(\delta)
 =\Theta\!\left(\frac{R\sqrt{K_2}}{\eps}\right).
\end{equation}
\end{theorem}

\begin{remark}\label{rem:marker-sharpness}
For the family of models studied in Theorem~\ref{thm:oracle-separation},
Theorem~\ref{thm:secondmoment} with $\beta=1/3$ gives an upper bound of
$\widetilde O(R\sqrt{K_2}/\eps)$ queries to $O_v$.
In the proof of Theorem~\ref{thm:oracle-separation}, we obtain the sharper
bound $O(R\sqrt{K_2}/\eps)$ by applying amplitude
estimation~\cite[Theorem~12]{BHMT2002} directly to the fraction of entries
equal to $2$. This bound matches the lower bound in
Theorem~\ref{thm:oracle-separation} up to constant factors.
\end{remark}

\begin{remark} \label{rem:separation-proof}
For the quantum lower bound, we pair tables that differ in
$\Theta(K\delta)$ row bits, so that their target values are more than
$2\eps$ apart. Any accurate estimator must therefore distinguish
the paired tables. In each changed row, we change the unique nonzero
entry from $1$ to $2$ and move it to a different column. A query
detects this change only if it hits the old or the new marked position.
The positive adversary method compares the number of paired tables
with the number of pairs that differ at a fixed entry. This gives
the lower bound $\Omega(\sqrt D/\delta)$. When $D=1$, changing the
row bits alone gives the bound $\Omega(1/\delta)$.
The matching upper bound follows by applying amplitude estimation
to the fraction of entries equal to $2$.
\end{remark}

The following proposition gives the corresponding classical query complexity. A classical value query returns $v(i,j)$ at a chosen pair $(i,j)$.

\begin{proposition} \label{prop:marker-classical-optimality}
Under the conditions of Theorem~\ref{thm:oracle-separation}, let
$R_{K,D}(\delta)$ be the minimum number of queries needed by a
randomized classical algorithm to return an estimate $\widehat V\in[L,U]$
of $\eta_1(F)$ within $\eps=R\delta$, with probability at least $2/3$
for every admissible table $v$. Each query reveals one entry of $v$,
and the query bound must hold on every run. 
Then
\begin{equation}\label{eq:optimal-oracle-classical}
 R_{K,D}(\delta)
 =\Theta\!\left(\frac{R^2K_2}{\eps^2}\right).
\end{equation}
\end{proposition}

\begin{remark} \label{rem:classical-separation-proof}
For the classical lower bound, we choose the row bits independently
under two Bernoulli laws whose means differ by order $\delta$.
An accurate estimator must distinguish these two cases.
Since the marked position in each row is uniform and hidden,
$n$ queries reveal only $O(n/D)$ row bits on average, even when
the queries are adaptive. Each revealed bit contributes only
$O(\delta^2)$ to the relative entropy between the two laws of the
observed queries and responses. Distinguishing the cases requires
this relative entropy to be bounded below by a positive constant,
giving the lower bound $\Omega(D/\delta^2)$.
The matching upper bound follows by scanning uniformly sampled rows
to recover and average their bits.
\end{remark}

Theorem~\ref{thm:oracle-separation} and
Proposition~\ref{prop:marker-classical-optimality} establish a sharp
quadratic separation for queries to the same one-step table, even with
strictly positive weights and known $Z=c_D/D$.  Their proofs are given in
Sections~\ref{proof:thm:oracle-separation} and
\ref{proof:prop:marker-classical-optimality}, respectively.

\section{Asian Option Pricing with the SABR Model}
\label{sec:financial-applications}\label{sec:main-sabr}
In this section we consider arithmetic Asian option pricing in the normal
SABR model. Fix a maturity $\tau>0$ and consider a filtered probability
space $
 (\Omega,\mathcal F,(\mathcal F_t)_{0\le t\le\tau},\mathbb Q)$
satisfying the usual conditions. Here $\mathbb Q$ is the risk-neutral pricing measure.
All expectations and Brownian motions below are understood
with respect to $\mathbb Q$.

We consider the elasticity-zero case of the SABR model of Hagan et al., specified in
\cite{HaganEtAl2002}. Let $(W,Z)$ be a two-dimensional standard Brownian motion.
Let $F_0\in\mathbb R$ and $\sigma_0>0$ be fixed constants and 
$(F_t,\sigma_t)_{0\le t\le\tau}$ be the unique strong solution of
\begin{equation}\label{eq:published-sabr}
 dF_t=\sigma_t\bigl(\rho\,dW_t+\sqrt{1-\rho^2}\,dZ_t\bigr),\qquad
 \sigma_t=\sigma_0e^{\nu W_t-\nu^2t/2}.
\end{equation}
Here $F_t$ denotes the forward price of the underlying asset at time $t$,
and $\sigma_t$ its instantaneous volatility. The parameter $\nu>0$ is the volatility of volatility,
and $\rho\in[-1,1]$ is the correlation between price and volatility.
The time-zero price $P$ of a continuous-average arithmetic Asian call with strike $K$ and constant discount rate $r\ge0$ is (see \cite{AlosNualartPravosud2025}) 
\begin{equation}\label{eq:sabr-contract}
 P=e^{-r\tau}\E[(\overline F-K)_+],\qquad
 \overline F=\tau^{-1}\int_0^\tau F_t\,dt.
\end{equation}

The following theorem establishes a quadratic quantum speedup, up to logarithmic factors, over the corresponding classical multilevel estimator for pricing arithmetic Asian options. We fix a compact parameter regime with $\tau,\sigma_0,\nu$ bounded above and
away from zero, bounded $|F_0|,|K|$, and bounded $r\ge0$. The constants in the complexity bounds may depend on this fixed parameter regime, but are uniform over all parameters within it.  In particular the bounds are uniform in $\rho$, including $\rho=\pm1$.
\begin{theorem} 
\label{thm:published-sabr}

Suppose the model parameters are rational numbers supplied explicitly,
each with binary encoding length at most $B_*$. Let $0<\eps<1/2$ and $0<\beta<1/2$. Then there is a quantum algorithm
returning an estimate $\widehat P$ of the price $P$ in
\eqref{eq:sabr-contract} such that
\[
 \Pr\bigl(|\widehat P-P|\le\eps\bigr)\ge1-\beta.
\]
The algorithm uses
\[
 \widetilde O\left(\operatorname{poly}(B_*)\eps^{-1}\log(2/\beta)\right)
 \quad\hbox{quantum gates}.
\]
The corresponding classical conditional multilevel Monte Carlo algorithm uses 
\[
 \widetilde O\left(\operatorname{poly}(B_*)\eps^{-2}\log(2/\beta)\right)
 \quad\hbox{classical operations}.
\]
Both complexity bounds account for time discretization and the
finite precision used to represent inputs and evaluate payoffs.
The quantum implementation, including the auxiliary registers needed
to reverse its computations, uses
$\widetilde O(\operatorname{poly}(B_*)\eps^{-1})$ qubits.
\end{theorem}
Theorem~\ref{thm:published-sabr} is proved in Section~\ref{sec:sabr-theorem-proof}. 

\begin{remark} 
The proof of Theorem~\ref{thm:published-sabr} combines conditional
integration with quantum multilevel Monte Carlo estimation.
Conditional on the volatility path, the arithmetic average is
Gaussian, so the conditional expected payoff has an explicit formula
involving two volatility integrals. Approximating these integrals on
nested time grids gives coupled approximations of the conditional
payoff. We bound the discretization bias, the second moments of the
differences between successive payoff approximations, and the error
and cost of evaluating these differences with finite precision.
 
As in Theorem~\ref{thm:secondmoment}, moment bounds control the cost of
quantum mean estimation; here this principle is applied separately
at each level to the difference between successive payoff approximations.
The quantum algorithm applies quantum mean estimation to these
differences, while the classical algorithm estimates their expectations
using sample averages.
\end{remark} 

\section{Proof of Theorem~\ref{thm:secondmoment}}
\label{app:estimation}\label{sec:estimation}\label{proof:thm:secondmoment}

Throughout this section, use the path functions $\alpha(x)=W(x)/B$
and $f(x)=(F(x)-L)/R$, $x\in\Omega$, and the scalar $z=Z/B$
from \eqref{eq:degeneracy}--\eqref{eq:payoff-rescaling}.
Define
\begin{equation}\label{eq:normalized-parameters}
 m=\eta_T(f), \qquad \delta=\frac{\eps}{R}\in(0,1),
\end{equation}
and note that 
\begin{equation}\label{eq:payoff-recovery}
 \eta_T(F)=L+Rm.
\end{equation}
Note that to prove Theorem~\ref{thm:secondmoment} it is therefore enough to estimate $m$ to error $\delta$.
The quantities $z$ and $m$ are used in the analysis, but neither is supplied to the algorithm.

We also define the path functions
\begin{equation}\label{eq:secondmoment-variables}
 Y_0(x)=\alpha(x),\qquad
 Y_1(x)=\alpha(x)(1+f(x)),\qquad x\in\Omega.
\end{equation}
Let $\mathbf X=(X_0,\ldots,X_T)$
be a random path with law $\Pp$ on $\Omega$,
and denote the means and variances of $Y_j(\mathbf X)$ by
\begin{equation}\label{eq:secondmoment-moment-definitions}
 \mu_j:=\E_{\Pp}[Y_j(\mathbf X)],\qquad
 \sigma_j^2:=\operatorname{Var}_{\Pp}(Y_j(\mathbf X)),
 \qquad j\in\{0,1\}.
\end{equation}
In order to prove Theorem~\ref{thm:secondmoment} we introduce the following sequence of lemmas. 

\begin{lemma}
\label{lem:positive-mean-reduction}
Let $K_2\ge\kappa_2$ be as in the hypothesis of
Theorem~\ref{thm:secondmoment}. With the definitions
in \eqref{eq:secondmoment-variables} and
\eqref{eq:secondmoment-moment-definitions}, we have
\begin{equation}\label{eq:secondmoment-means}
 \mu_0=z,\qquad \mu_1=z(1+m).
\end{equation}
Additionally, $\mu_0,\mu_1>0$, $\mu_1/\mu_0=1+m\in[1,2]$, and
\begin{equation}\label{eq:secondmoment-coefficients}
 \frac{\sigma_0}{\mu_0}
 =\sqrt{\kappa_2-1}\le\sqrt{K_2},\qquad
 \frac{\sigma_1}{\mu_1}\le2\sqrt{K_2}.
\end{equation}
\end{lemma}
\begin{proof}
Using the definitions of $Z$ and $\alpha$ in \eqref{z-def}
and \eqref{eq:degeneracy}, together with
\eqref{eq:secondmoment-variables} and
\eqref{eq:secondmoment-moment-definitions}, gives
\[
 \mu_0=\sum_{x\in\Omega}\Pp(x)\alpha(x)
      =\frac1B\sum_{x\in\Omega}\Pp(x)W(x)
      =\frac ZB=z.
\]
Next, the weighted law \eqref{eq:weighted-path-law} and the
definition of $m$ in \eqref{eq:normalized-parameters} give
\begin{equation}\label{eq:weighted-payoff-mean}
\begin{aligned}
 \E_{\Pp}[\alpha(\mathbf X)f(\mathbf X)]
 &=\frac1B\sum_{x\in\Omega}\Pp(x)W(x)f(x)\\
 &=\frac ZB\sum_{x\in\Omega}\eta_T(x)f(x)=zm.
\end{aligned}
\end{equation}
Both factors are evaluated on the same random path; no independence
between them is assumed. Substituting \eqref{eq:weighted-payoff-mean}
into \eqref{eq:secondmoment-variables} yields
\[
 \mu_1=\E_{\Pp}[\alpha(\mathbf X)]
       +\E_{\Pp}[\alpha(\mathbf X)f(\mathbf X)]
       =z+zm=z(1+m),
\]
which proves \eqref{eq:secondmoment-means}. Since $\eta_T$ is a
probability measure and $0\le f\le1$ by
\eqref{eq:payoff-rescaling} and \eqref{eq:normalized-parameters}, we have $m\in[0,1]$.
Together with $z=Z/B>0$, this proves positivity of both means and
the claimed bound on their ratio.

From \eqref{eq:degeneracy},
\eqref{eq:relative-second-moment} and
\eqref{eq:secondmoment-variables} we have 
\begin{equation}\label{eq:scaled-weight-second-moment}
 \E_{\Pp}[Y_0(\mathbf X)^2]
 =\frac{\E_{\Pp}[W(\mathbf X)^2]}{B^2}
 =\kappa_2 z^2.
\end{equation}
Recall the variance definition in \eqref{eq:secondmoment-moment-definitions}.
Subtracting $\mu_0^2=z^2$ from \eqref{eq:scaled-weight-second-moment} gives
$\sigma_0^2=z^2(\kappa_2-1)$, and hence the first bound in
\eqref{eq:secondmoment-coefficients} follows since 
$\kappa_2\le K_2$. For the second bound,
\eqref{eq:secondmoment-variables} and \eqref{eq:payoff-rescaling}
give $0\le Y_1(x)\le2\alpha(x)$. Hence, using \eqref{eq:secondmoment-moment-definitions} and
\eqref{eq:scaled-weight-second-moment} we get 
\[
 \sigma_1^2\le\E_{\Pp}[Y_1(\mathbf X)^2]
 \le4\E_{\Pp}[\alpha(\mathbf X)^2]=4\kappa_2 z^2.
\]
Dividing by $\mu_1^2=z^2(1+m)^2\ge z^2$ from
\eqref{eq:secondmoment-means} and using
$\kappa_2\le K_2$ proves the second bound in
\eqref{eq:secondmoment-coefficients}.
\end{proof}

The following lemma connects the supplied numerical circuits to the quantum
mean estimator used in the proof of Theorem~\ref{thm:secondmoment}.
Recall that $N=|\chi|$
is the number of states of the Markov chain. Each state is encoded in
$\lceil\log_2N\rceil$ qubits, so a path
$x=(x_0,\ldots,x_T)\in\Omega=\chi^{T+1}$ uses
$n_{\rm path}=(T+1)\lceil\log_2N\rceil$ path qubits.

\begin{lemma} 
\label{lem:numerical-mean-access}
Under Assumption~\ref{assum:numerical-access}, 
for $j\in\{0,1\}$, let $b_j$ be the number of qubits encoding
$Y_j(x)$ from \eqref{eq:secondmoment-variables} and $w_j$ the number
of retained workspace qubits. Set $n_j=n_{\rm path}+w_j+b_j$.
Then there is a unitary circuit $\mathcal A_j$ on $\mathbb C^{2^{n_j}}$ such that
\begin{equation}\label{eq:numerical-mean-preparation}
 \mathcal A_j\ket{0^{n_j}}
 =\sum_{x\in\Omega}\sqrt{\Pp(x)}\ket{x}
       \otimes\ket{r_{j,x}}\otimes\ket{Y_j(x)}, 
\end{equation}
where $\ket{x}\in\mathbb C^{2^{n_{\rm path}}},\ket{r_{j,x}}\in\mathbb C^{2^{w_j}}, \ket{Y_j(x)}\in\mathbb C^{2^{b_j}}$. 
The workspace state $\ket{r_{j,x}}$ collects the original path workspace and any auxiliary registers
left by the numerical evaluation, and $\mathcal A_j^\dagger$ can reverse the preparation.
Each quantum experiment on these
variables uses $O(1)$ calls to the path-preparation circuit
$A_{\rm path}$ in \eqref{eq:path} or \eqref{eq:path-workspace},
the numerical evaluation circuits for $\alpha,f$ in
Assumption~\ref{assum:numerical-access}, and their adjoints,
together with reversible arithmetic.
\end{lemma}
\begin{proof}
Let $w$ and $\ket{r_x}$ be as in \eqref{eq:path-workspace}.
By Assumption~\ref{assum:numerical-access}, evaluating $\alpha,f$
and computing $Y_j$ from \eqref{eq:secondmoment-variables} gives a
unitary circuit $\mathcal U_j$ with
\begin{equation}\label{eq:numerical-evaluation-map}
 \mathcal U_j\bigl(\ket{x}\ket{r_x}\ket{0^{w_j-w+b_j}}\bigr)
 =\ket{x}\ket{r_{j,x}}\ket{Y_j(x)}.
\end{equation}
Call each evaluation circuit in Assumption~\ref{assum:numerical-access}
once to store $\alpha(x)$ and $f(x)$ in separate, initially zero
registers. To write $Y_j(x)$ into the output register, copy $\alpha(x)$
for $j=0$ or compute $\alpha(x)(1+f(x))$ by reversible arithmetic for
$j=1$, as in \eqref{eq:secondmoment-variables}. Neither step requires
another evaluation. The workspace $\ket{r_{j,x}}$ in
\eqref{eq:numerical-evaluation-map} retains the unchanged path workspace
$\ket{r_x}$, both stored values, and any circuit-dependent intermediate
data (for example, $1+f(x)$) needed for inversion.

Extending each circuit by the identity on unused registers, set
\begin{equation}\label{eq:numerical-preparation-composition}
 \mathcal A_j=\mathcal U_j A_{\rm path}.
\end{equation}
From \eqref{eq:path-workspace} and
\eqref{eq:numerical-evaluation-map} we get
\eqref{eq:numerical-mean-preparation}. Taking norms
in \eqref{eq:numerical-evaluation-map} gives $\|r_{j,x}\|=1$: 
$\mathcal U_j$ is unitary, its input has norm one, and its path and
output factors are unit vectors. It follows that 
\begin{equation}\label{eq:numerical-output-law}
\begin{aligned}
 \Pr(\text{measured output}=y)
 &=\left\|\sum_{x:\,Y_j(x)=y}\sqrt{\Pp(x)}\,
                 \ket{x}\otimes\ket{r_{j,x}}\right\|^2\\
 &=\sum_{x:\,Y_j(x)=y}\Pp(x)\,\|r_{j,x}\|^2
 =\Pp\bigl(Y_j(\mathbf X)=y\bigr).
\end{aligned}
\end{equation}
Taking adjoints in \eqref{eq:numerical-preparation-composition} gives
\begin{equation}\label{eq:numerical-mean-unpreparation}
 \mathcal A_j^\dagger=A_{\rm path}^\dagger\mathcal U_j^\dagger.
\end{equation}
First $\mathcal U_j^\dagger$ reverses the output computation using
the retained values $\alpha(x),f(x)$, resetting the output and its
arithmetic workspace to zero. It then reverses the evaluations of
$f$ and $\alpha$, resetting their value and auxiliary registers to zero.
Finally, $A_{\rm path}^\dagger$ undoes the path preparation, including
its original workspace $\ket{r_x}$.

By \eqref{eq:numerical-preparation-composition}, preparation uses one
call to $A_{\rm path}$ and one call to each evaluation circuit for
$\alpha$ and $f$. By \eqref{eq:numerical-mean-unpreparation}, inversion
uses the corresponding adjoints once each. The same counts hold for
controlled versions. Measurement, comparisons, centring and interval rotations use the
stored value $Y_j(x)$ and require no further input-circuit calls.
\end{proof}

We briefly present the quantum mean estimator introduced by \citet{Hamoudi2021}.  Algorithm~2 therein first computes the median $a$ of independent samples of $Y$. With sufficiently many samples, the
median lies within two standard deviations of the mean $\mu$ with high
probability. For fixed $a$, taking expectations over a fresh draw of
$Y$ gives
\[
 \mu=a+\E[\max\{Y-a,0\}]-\E[\max\{a-Y,0\}].
\]

Let $D$ denote either of the two distances, $\max\{Y-a,0\}$ or
$\max\{a-Y,0\}$. The algorithm chooses a cutoff $q$ so that $\P(D>q)$
is small and partitions $(0,q]$ into intervals whose successive upper
endpoints double. For each interval $I=(s,b]$, it estimates the
contribution to $\E[D]$ by counting distances outside $I$ as zero.

Write $S$ for the finite support of $D$ and $p_d=\P(D=d)$ for $d\in S$.
With $a$ fixed, we compute $D$ from the value of $Y$ prepared by
Lemma~\ref{lem:numerical-mean-access}. Grouping terms with the same
value $d$ gives the state
\[
 \sum_{d\in S}\sqrt{p_d}\,\ket{d}\ket{r_d},
\]
where $\ket{r_d}$ is the normalised state of the remaining registers
for that value of $d$. The probabilities $p_d$ enter through the
preparation of $Y$.

Fix an interval $I=(s,b]$ of the partition, with $0\le s<b$, and set
$w_I(d)=(d/b)\mathbf 1_{\{d\in I\}}$ for $d\in S$. Then
$0\le w_I(d)\le1$ and $b\,w_I(d)=d\mathbf 1_{\{d\in I\}}$.
Append a qubit in state $\ket{0}$ and, conditional on the value $d$,
rotate it about the $y$-axis through the angle
$2\arcsin\sqrt{w_I(d)}$~\cite[proof of Proposition~12]{Hamoudi2021}. The resulting
state is
\[
 \ket{\psi_I}=\sum_{d\in S}\sqrt{p_d}\,\ket{d}\ket{r_d}
 \bigl(\sqrt{1-w_I(d)}\,\ket{0}+\sqrt{w_I(d)}\,\ket{1}\bigr).
\]
If $M_I$ denotes the measurement outcome of the last qubit, then
$\P(M_I=1\mid D=d)=w_I(d)$. Hence
\[
 \pi_I:=\P(M_I=1)=\sum_{d\in S}p_d w_I(d)
 =\frac{1}{b}\sum_{d\in S\cap I}d\,p_d
 =\frac{1}{b}\E[D\,\mathbf 1_{\{D\in I\}}].
\]

One amplitude amplification step changes the sign of the terms with
last qubit $\ket{1}$ and then reflects about $\ket{\psi_I}$ using the
preparation circuit and its inverse. Writing
$\theta_I=\arcsin\sqrt{\pi_I}$, the probability of observing $1$ after
$k$ such steps is $\sin^2((2k+1)\theta_I)$. Amplitude estimation uses
controlled powers of this operation to estimate $\pi_I$
\cite[Theorem~6 and Proposition~12]{Hamoudi2021}.

If $\widehat\pi_I$ is the estimate for $I=(s,b]$, summing
$b\widehat\pi_I$ over the partition estimates
$\E[D\mathbf 1_{\{D\le q\}}]$. The omitted contribution satisfies
\[
 \E[D\mathbf 1_{\{D>q\}}]\le\sqrt{\E[D^2]\P(D>q)}
\]
by the Cauchy--Schwarz inequality. If $\widehat m_+$ and $\widehat m_-$
denote the estimates for the upward and downward distances,
respectively, the mean estimator returns $a+\widehat m_+-\widehat m_-$.

For a Markov path drawn under $\Pp$, let $\alpha=W/B$ be its weight
divided by the known bound $B$ and $f$ its payoff rescaled to $[0,1]$.
Algorithm~\ref{alg:normalized-estimation} estimates the means of $\alpha$
and $\alpha(1+f)$. By \eqref{eq:secondmoment-means}, these are $Z/B$
and $(Z/B)(1+\eta_T(f))$. Dividing the second estimate by the first
and subtracting $1$ thus estimates the weighted mean $\eta_T(f)$
without knowing the normalizing constant $Z$.

At fixed confidence and cost, Hamoudi's error bound is proportional to
the standard deviation~\cite[Theorem~13]{Hamoudi2021}. Here the given
bound $K_2\ge\E_{\Pp}[W^2]/Z^2$ ensures that each standard deviation
is at most $2\sqrt{K_2}$ times its mean by
\eqref{eq:secondmoment-coefficients}. We can thus choose the number
of experiments for an error of at most a prescribed fraction of the mean. This is made precise in the following lemma.

\begin{lemma} 
\label{lem:subgaussian-relative}\label{proof:lem:subgaussian-relative}
Let $Y$ be a coherently prepared numerical random variable with
mean $\mu\ne0$ and finite variance $\sigma^2$. Suppose
$D\ge\max\{1,\sigma/|\mu|\}$ is known. For any 
$\theta\in(0,1)$ and $\eta\in(0,1/2)$, fix  
\begin{equation}\label{eq:subgaussian-sample-parameter}
 n\ge\max\left\{2,\frac D\theta\log\frac1\eta\right\}.
\end{equation}
Then there exists a quantum algorithm using at most
\begin{equation}\label{eq:subgaussian-budget}
 O\!\left(n\log^{3/2}(2n)\log(2\log(2n))\right)
\end{equation}
quantum experiments and returning an estimate $\widehat\mu$ satisfying
\[
 \Pr\!\left(|\widehat\mu-\mu|\le\theta|\mu|\right)\ge 1-\eta.
\]
The algorithm uses at most \eqref{eq:subgaussian-budget} quantum
experiments on every run, including runs on which the estimate fails
to meet the stated accuracy. For fixed $D,\theta,\eta$, this budget
does not depend on the magnitude of $\mu$.
\end{lemma}

\begin{proof}
Since $D\ge1$ and $\theta<1$, \eqref{eq:subgaussian-sample-parameter}
implies $n\ge\log(1/\eta)$. We may therefore apply Hamoudi's theorem
\cite[Theorem~13]{Hamoudi2021} with time parameter $n$ and failure
probability $\eta$. With probability at least $1-\eta$,
\[
 |\widehat\mu-\mu|
 \le \frac{\sigma\log(1/\eta)}{n}
 \le \frac{D|\mu|\log(1/\eta)}{n}
 \le \theta|\mu|,
\]
where the last two inequalities use $\sigma\le D|\mu|$ and
\eqref{eq:subgaussian-sample-parameter}, respectively.

The same theorem gives the experiment bound \eqref{eq:subgaussian-budget}.
It holds on every run: the quantile search has a prescribed experiment
limit, and the remaining steps have fixed budgets
\cite[Algorithms~1--2]{Hamoudi2021}. Since $n$ can be chosen using only
$D,\theta,\eta$, the budget does not depend on the magnitude of $\mu$.
\end{proof}

The following elementary bound controls the ratio error in
Algorithm~\ref{alg:normalized-estimation}; it is also used in the
classical proof.

\begin{lemma}[Stability of a ratio]\label{lem:ratio-stability}
Let $a,\widehat a,\widehat b\in\mathbb R$ and $b>0$. Suppose that,
for some $M_0>0$, $r_a\ge0$, and $0\le r_b<1$,
\begin{equation}\label{eq:cond}
 \left|\frac{a}{b}\right|\le M_0,\qquad
 |\widehat a-a|\le r_a b,\qquad
 |\widehat b-b|\le r_b b.
\end{equation}
Then $\widehat b>0$ and
\begin{equation}\label{eq:ratio-stability}
 \left|\frac{\widehat a}{\widehat b}-\frac{a}{b}\right|
 \le \frac{r_a+M_0r_b}{1-r_b}.
\end{equation}
\end{lemma}
\begin{proof}
From \eqref{eq:cond} we have $\widehat b\ge(1-r_b)b>0$. Subtracting
the two ratios and collecting terms gives
\[
 \frac{\widehat a}{\widehat b}-\frac ab
 =\frac{(\widehat a-a)-(a/b)(\widehat b-b)}{\widehat b}.
\]
The triangle inequality and \eqref{eq:cond} bound the numerator by
$(r_a+M_0r_b)b$, proving \eqref{eq:ratio-stability}.
\end{proof}

\begin{proof}[Proof of Theorem~\ref{thm:secondmoment}]
We verify Algorithm~\ref{alg:normalized-estimation}.
Let $\delta=\eps/R\in(0,1)$ as in \eqref{eq:normalized-parameters}.
By \eqref{eq:secondmoment-means} and \eqref{eq:secondmoment-coefficients},
both means are positive and $D=2\sqrt{K_2}\ge1$ bounds both ratios
$\sigma_j/\mu_j$. Choose $\theta=\delta/16$ and $\eta=\beta/4$ for each mean.
We reserve half of the relative-error tolerance for the mean estimator
and half for rounding its output. Accordingly, set
\begin{equation}\label{eq:K2-timeparameter}
 n_2=\left\lceil\frac{2D}{\theta}\log\frac1\eta\right\rceil
    =\left\lceil\frac{64\sqrt{K_2}}{\delta}\log\frac4\beta\right\rceil,
\end{equation}
which satisfies \eqref{eq:subgaussian-sample-parameter} with relative
tolerance $\theta/2$. Using the circuits from
Lemma~\ref{lem:numerical-mean-access}, apply
Lemma~\ref{lem:subgaussian-relative} to each $Y_j(\mathbf X)$ with
$n=n_2$ and tolerance $\theta/2$, obtaining outputs $\mu_j^*$.

Let $a_{\rm enc}>0$ be the smallest positive number representable in
the supplied numerical format for $\alpha$; with $b$ fractional bits,
one may take $a_{\rm enc}=2^{-b}$. Since $\alpha>0$ on
$\supp(\Pp)$, we have $\mu_j\ge\mu_0\ge a_{\rm enc}$.
Round each $\mu_j^*$ to a binary rational $\widehat\mu_j$ with
absolute error at most $\theta a_{\rm enc}/2$.
Whenever the mean estimate succeeds,
\[
 |\widehat\mu_j-\mu_j|
 \le |\widehat\mu_j-\mu_j^*|+|\mu_j^*-\mu_j|
 \le \frac{\theta a_{\rm enc}}2+\frac{\theta\mu_j}2
 \le\theta\mu_j.
\]
This rounding uses classical arithmetic on the estimator's output and
requires no additional input-circuit calls. Its precision depends on
the supplied numerical format, without requiring the value of $Z$.
Let $G$ be the event that both rounded estimates satisfy
\begin{equation}\label{eq:secondmoment-relative-errors}
 |\widehat\mu_j-\mu_j|\le\theta\mu_j,\qquad j=0,1.
\end{equation}
Each inequality fails with probability at most $\eta$, so
$\Pr(G^c)\le 2\eta=\beta/2$ by the union bound.

To recover the payoff $\eta_T(F)$ from these two estimates, recall that
$\mu_0=z$ and $\mu_1=z(1+m)$ by \eqref{eq:secondmoment-means}.
The unknown factor $z$ cancels in their ratio: $m=\mu_1/\mu_0-1$.
On $G$, $\widehat\mu_0\ge(1-\theta)\mu_0>0$, so we can estimate $m$
by $t=\widehat\mu_1/\widehat\mu_0-1$, where $\widehat\mu_1$ estimates $\mu_1$ and $\widehat\mu_0$ estimates $\mu_0$.
Since $\mu_1/\mu_0=1+m\le2$, \eqref{eq:secondmoment-relative-errors}
gives the two bounds
\[
 |\widehat\mu_1-\mu_1|\le\theta\mu_1\le2\theta\mu_0,
 \qquad
 |\widehat\mu_0-\mu_0|\le\theta\mu_0.
\]
These bounds satisfy the hypotheses \eqref{eq:cond} of Lemma~\ref{lem:ratio-stability}
with $a=\mu_1$, $b=\mu_0$, $M_0=2$, $r_a=2\theta$ and $r_b=\theta$.
By \eqref{eq:ratio-stability} and $\theta=\delta/16$,
\begin{equation}\label{eq:secondmoment-ratio-error}
 |t-m|=\left|\frac{\widehat\mu_1}{\widehat\mu_0}
              -\frac{\mu_1}{\mu_0}\right|
 \le\frac{4\theta}{1-\theta}<\frac\delta2.
\end{equation}

The true means satisfy $\mu_0\le\mu_1\le2\mu_0$, but the two
estimates need not satisfy the same inequalities, even on $G$.
For example, if $\widehat\mu_1>2\widehat\mu_0$, then $t>1$
and $L+Rt>L+R=U$. To ensure that the estimated payoff $\hat V$ lies in $[L,U]$,
we choose the estimated normalized value $\widehat m$ in $[0,1]$.
Fix a grid in $[0,1]$ containing both
endpoints, with spacing at most $\delta/4$. Set
\[
 \widehat m=
 \begin{cases}
  0, & t<0,\\
  \text{largest grid point not exceeding }t, & 0\le t\le1,\\
  1, & t>1.
 \end{cases}
\]
Since $0\le m\le1$, if $t<0$ then
$|\widehat m-m|=m\le m-t=|t-m|$. If $t>1$ then
$|\widehat m-m|=1-m\le t-m=|t-m|$. For $0\le t\le1$, the grid
spacing gives $|\widehat m-t|\le\delta/4$, so the triangle inequality
gives $|\widehat m-m|\le|t-m|+\delta/4$.
Thus in all three cases, \eqref{eq:secondmoment-ratio-error} gives,
on $G$,
\[
 |\widehat m-m|\le |t-m|+\frac{\delta}{4}<\frac{\delta}{2}+\frac{\delta}{4}=\frac{3\delta}{4}.
\]
The algorithm returns $\widehat V=L+R\widehat m$. Since
$\eta_T(F)=L+Rm$ by \eqref{eq:payoff-recovery} and $R\delta=\eps$
by \eqref{eq:normalized-parameters}, this gives
$|\widehat V-\eta_T(F)|=R|\widehat m-m|<3\eps/4$ on $G$.

The algorithm uses this rule whenever $\widehat\mu_0>0$ and returns
$\widehat V=L$ otherwise. This fallback can occur only on $G^c$ as
we have proved that $\widehat\mu_0>0$ on $G$.

By Lemma \ref{proof:lem:subgaussian-relative} there exists a constant
$C_{\rm mean}>0$, independent of the distribution of $Y_j$,
$K_2$, $\delta$ and $\beta$, such that each mean estimate uses
at most
\[
 C_{\rm mean}n_2\log^{3/2}(2n_2)\log(2\log(2n_2))
\]
quantum experiments.
By Lemma~\ref{lem:numerical-mean-access},
each experiment uses at most $C_{\rm call}$ input-circuit calls,
where $C_{\rm call}$ is a universal constant for implementing the
numerical operations. Thus the two mean estimates together use at most
\begin{equation}\label{eq:secondmoment-call-budget}
 Q_2:=\left\lceil
 2C_{\rm call}C_{\rm mean} n_2\log^{3/2}(2n_2)\log(2\log(2n_2))
 \right\rceil
\end{equation}
input-circuit calls. The factor $2$ accounts for estimating both
$\mu_0$ and $\mu_1$. Forming the ratio and the final payoff uses
only classical arithmetic. Using \eqref{eq:K2-timeparameter} and
$\delta=\eps/R$ from \eqref{eq:normalized-parameters} gives
\[
 n_2=O\!\left(\frac{R\sqrt{K_2}}{\eps}\log\frac2\beta\right).
\]
Substitution into \eqref{eq:secondmoment-call-budget} proves
\eqref{eq:K2-noscale}, with the two logarithmic factors in $n_2$
absorbed into $\widetilde O$. The budget holds on every run and is
chosen using only $K_2,R,\eps,\beta$.

\end{proof}

\begin{remark}[Implementation of the estimator]
In the proof of Theorem~\ref{thm:secondmoment}, the estimates
$\widehat\mu_0,\widehat\mu_1$ have finite numerical representations,
but their rational quotient may require rounding, as with $1/3$
in binary or decimal notation. When $\widehat\mu_0>0$, division
can be avoided because, for each rational grid point $q$,
\[
 q\le t:=\widehat\mu_1/\widehat\mu_0-1
 \quad\Longleftrightarrow\quad
 (1+q)\widehat\mu_0\le\widehat\mu_1.
\]
These comparisons use exact integer arithmetic and determine the
endpoint cases and, for $t\in[0,1]$, the largest grid point below
or equal to $t$. Thus no division error is introduced.
\end{remark}

We end this section by making the algorithm in Theorem~\ref{thm:secondmoment} explicit below.
Its quantum subroutine is Hamoudi's mean estimator
\cite[Theorem~13]{Hamoudi2021}, in the relative-error form of
Lemma~\ref{lem:subgaussian-relative}. Our construction applies this
subroutine to two nonnegative random variables and recovers the
normalized payoff from their ratio.

\begin{algorithm}[H]
\caption{Normalized Feynman--Kac estimation}\label{alg:normalized-estimation}
\begin{algorithmic}[1]
\Require The circuits in Assumption~\ref{assum:numerical-access},
$L,U$, $K_2\ge\kappa_2$, $0<\eps<R=U-L$, and $0<\beta<1/2$.
\State Set $\delta=\eps/R$, $\theta=\delta/16$, $\eta=\beta/4$,
$D=2\sqrt{K_2}$, and
$n=\lceil (2D/\theta)\log(1/\eta)\rceil$.
\State Let $a_{\rm enc}>0$ be the smallest positive value in the
supplied numerical format for $\alpha$.
\State Construct coherent numerical samplers for
$Y_0=\alpha(\mathbf X)$ and
$Y_1=\alpha(\mathbf X)(1+f(\mathbf X))$ under the path law $\Pp$,
keeping the auxiliary registers needed to reverse each preparation circuit
(Lemma~\ref{lem:numerical-mean-access}).
\For{$j=0,1$}
\State Apply the mean estimator of
Lemma~\ref{lem:subgaussian-relative} to $Y_j$ with parameters
$(D,\theta/2,\eta,n)$, obtaining $\mu_j^*$.
\State Round $\mu_j^*$ to a binary rational $\widehat\mu_j$ with
absolute error at most $\theta a_{\rm enc}/2$.
\EndFor
\If{$\widehat\mu_0\le0$}
\State \Return $L$.
\EndIf
\State Set $t=\widehat\mu_1/\widehat\mu_0-1$,
$M=\lceil4/\delta\rceil$, and
$\widehat m=M^{-1}\lfloor M\min\{1,\max\{0,t\}\}\rfloor$.
\State \Return $\widehat V=L+R\widehat m$.
\end{algorithmic}
\end{algorithm}

To see why this construction works, write
$z=\E_{\Pp}[\alpha]>0$ and
$m=\E_{\Pp}[\alpha f]/z\in[0,1]$.
Then $\mu_0=z$, $\mu_1=z(1+m)$, and
$\eta_T(F)=L+R(\mu_1/\mu_0-1)$.
The shift by one ensures that both means are positive, even when
$m=0$, and their coefficients of variation are at most
$2\sqrt{K_2}$; see \eqref{eq:secondmoment-coefficients}.
Thus both means can be estimated relatively without knowing $z$.
The ratio error is less than $\delta/2$ when both estimates succeed;
clipping and rounding contribute at most another $\delta/4$.
The bound counts calls to the supplied circuits; their implementation
costs are separate. The algorithm requires neither the value of $Z$
nor a separately supplied lower bound on it. The numerical format
determines the precision used to round the mean estimates, and does
not enter the query bound.

\section{Proof of Theorem~\ref{thm:oracle-separation}}
\label{proof:thm:oracle-separation}\label{sec:oracle-separation}
\label{app:oracle-optimality}\label{sec:main-oracles}\label{sec:oracle-optimality-proof}
In order to prove Theorem~\ref{thm:oracle-separation}, we first
compute the moments of the class of models 
\eqref{eq:marker-table}--\eqref{eq:marker-model} and relate its
numerical evaluation circuits to the value oracle $O_v$ in \eqref{eq:marker-oracle}.
We then prove a lower bound for estimating the average of its
hidden bits, using the following two lemmas. Finally,
we transfer that bound to $\eta_1(F)$ and construct an estimator
with the same query order.

Throughout this section, $K$ is the number of blocks, $D$ is the
number of sites in each block, and $b_i$ is the bit at the marked
site of block $i$, as defined in \eqref{eq:marker-table}.
The constants $h_D,c_D$ are those in \eqref{eq:marker-background}.
Since $0<W\le1$, we use $B=1$ in \eqref{eq:degeneracy}, so that
$\alpha=W$ and $z=Z$. The first lemma identifies the dependence
of the normalized payoff on the hidden bits.

\begin{lemma} 
\label{lem:marker-moments}
For the class of models \eqref{eq:marker-table}--\eqref{eq:marker-model} we have
\begin{equation}\label{eq:block-normalizer}
 \begin{aligned}
 z=Z&=\frac{c_D}{D},\qquad
 \kappa_2=\frac{D[1+(D-1)h_D^2]}{c_D^2}\in[16D/25,D],\\
 \eta_1(F)&=L+\frac{R}{c_D}m_b,\qquad
 m_b:=\frac1K\sum_{i=1}^K b_i.
 \end{aligned}
\end{equation}
Moreover this class satisfies Assumption~\ref{assum:numerical-access}.
Each numerical evaluation of $\alpha$ or $f$, including inverse and
controlled evaluations, can be implemented with $O(1)$ queries to $O_v$.
\end{lemma}

\begin{proof}
From \eqref{eq:reference-path-law} it follows that each realization of the path $(X_0,X_1)$ denoted by $((i,j),(i,j))$ has probability $1/(KD)$. In each block, the
marked path has weight $1$ and the remaining $D-1$ paths have
weight $h_D$, by \eqref{eq:marker-model}. Consequently,
\begin{equation}\label{eq:marker-weight-moments}
\begin{aligned}
 Z=\E_{\Pp}[W]
 &=\frac1{KD}\sum_{i=1}^K\bigl(1+(D-1)h_D\bigr)
   =\frac{c_D}{D},\\
 \E_{\Pp}[W^2]
 &=\frac1{KD}\sum_{i=1}^K\bigl(1+(D-1)h_D^2\bigr)
   =\frac{1+(D-1)h_D^2}{D}.
\end{aligned}
\end{equation}
From \eqref{eq:marker-model} it follows that the payoff on the marked path in block $i$ is $L+Rb_i$, while
it is $L$ on every unmarked path. Thus
\[
 \E_{\Pp}[WF]
 =\frac1{KD}\sum_{i=1}^K
       \bigl(L+Rb_i+(D-1)h_DL\bigr)
 =\frac{Lc_D}{D}+\frac{R}{KD}\sum_{i=1}^K b_i.
\]
Dividing by $Z=c_D/D$ gives the formula for $\eta_1(F)$ in
\eqref{eq:block-normalizer}. Dividing the second identity in
\eqref{eq:marker-weight-moments} by $Z^2$ gives the stated formula
for $\kappa_2$, using \eqref{eq:relative-second-moment}.
Since $c_D\le5/4$ by \eqref{eq:marker-background},
\[
 \kappa_2
 =\frac{D[1+(D-1)h_D^2]}{c_D^2}
 \ge\frac{D}{c_D^2}\ge\frac{16D}{25}.
\]
For the upper bound, $0<W\le1$ implies $W^2\le W$. Together
with $Z=c_D/D$ and $c_D\ge1$, this gives
\[
 \kappa_2=\frac{\E_{\Pp}[W^2]}{Z^2}
 \le\frac1Z=\frac{D}{c_D}\le D.
\]
This proves all the moment assertions in \eqref{eq:block-normalizer}.

We next verify the numerical access in
Assumption~\ref{assum:numerical-access}. The uniform reference law
and the transition $X_1=X_0$ do not depend on the unknown table $v$.
Hence the reference-path preparation and its inverse require no
queries of $O_v$. With $B=1$, \eqref{eq:degeneracy},
\eqref{eq:payoff-rescaling} and \eqref{eq:marker-model} give
\[
 \alpha(x)=h_D+(1-h_D)\mathbf1_{\{v(x_0)\ne0\}},
 \qquad f(x)=\mathbf1_{\{v(x_1)=2\}}.
\]
Since $h_D$ is dyadic, both values have exact finite binary encodings.
A reversible evaluation of either quantity uses two calls to $O_v$:
one to obtain the relevant table entry and one to erase it after the
output has been computed and stored separately. The inverse has the
same cost. For a controlled evaluation, only the intervening arithmetic
is controlled, so two oracle calls again suffice.
\end{proof}

Let $\mathcal U$ and $\Sigma$ be nonempty finite sets with
$|\Sigma|\le4$. Choose distinct binary labels
$\operatorname{enc}(s)\in\{0,1\}^2$ for $s\in\Sigma$.
For a function $f:\mathcal U\to\Sigma$, define the unitary operator
$O_f$ on $\mathbb C^{|\mathcal U|}\otimes\mathbb C^4$ by
\[
 O_f\ket{u}\ket{z}
 =\ket{u}\ket{z\oplus\operatorname{enc}(f(u))},
 \qquad u\in\mathcal U,\quad z\in\{0,1\}^2,
\]
where the basis vectors are labelled by $u$ and $z$, and $\oplus$
denotes componentwise addition modulo $2$. A value query is one
application of $O_f$.
The following lemma gives a lower bound for deciding which of two
classes contains $f$. The matrix $A$ is used only to establish this
bound. Throughout, $\|\cdot\|$ denotes the Euclidean operator norm.

\begin{lemma}\label{lem:positive-adversary}
Let
\[
 \mathcal X=\{f_1,\ldots,f_m\},\qquad
 \mathcal Y=\{g_1,\ldots,g_n\}
\]
be disjoint nonempty finite sets of functions from $\mathcal U$ to
$\Sigma$, listed in arbitrary fixed orders. In particular,
$f_i(u),g_j(u)\in\Sigma$ for every $u\in\mathcal U$.
Let $A=(a_{ij})\in\mathbb R^{m\times n}$ be a nonzero matrix
with nonnegative entries. For each $u\in\mathcal U$, define
$A_u\in\mathbb R^{m\times n}$ by
\begin{equation}\label{eq:adversary-restriction}
 (A_u)_{ij}=
 \begin{cases}
  a_{ij}, & f_i(u)\ne g_j(u),\\
  0,      & f_i(u)=g_j(u),
 \end{cases}
 \qquad 1\le i\le m,\quad 1\le j\le n.
\end{equation}
Every quantum algorithm that, using $O_f$, correctly decides whether
$f\in\mathcal X$ or $f\in\mathcal Y$ with probability at least
$2/3$ for each $f\in\mathcal X\cup\mathcal Y$ requires
\begin{equation}\label{eq:positive-adversary-bound}
 \Omega\!\left(
 \frac{\|A\|}{\max_{u\in\mathcal U}\|A_u\|}
 \right)
\end{equation}
queries in the worst case.
\end{lemma}

\begin{proof}
For each $f\in\mathcal X\cup\mathcal Y$, define
\[
 \widetilde f:\mathcal U\times\{1,2\}\to\{0,1\},
 \qquad
 \widetilde f(u,q)=\bigl(\operatorname{enc}(f(u))\bigr)_q,
\]
where the subscript $q$ selects the $q$th bit. We apply the
adversary theorem to these binary-valued functions, counting queries
to individual coordinates $(u,q)$.
If $f,g\in\mathcal X\cup\mathcal Y$ satisfy
$\widetilde f=\widetilde g$, then
$\operatorname{enc}(f(u))=\operatorname{enc}(g(u))$
for every $u\in\mathcal U$. Injectivity of $\operatorname{enc}$
therefore implies $f(u)=g(u)$ for every $u$, and hence $f=g$.
Thus $f\mapsto\widetilde f$ is injective, and the two classes of
encoded functions remain disjoint.

In the order
$\widetilde f_1,\ldots,\widetilde f_m,
 \widetilde g_1,\ldots,\widetilde g_n$,
define
\be \label{gam-mat}
 \Gamma=
 \begin{pmatrix}
  0_{m\times m}&A\\
  A^{\mathsf T}&0_{n\times n}
 \end{pmatrix}.
\ee
The zero diagonal blocks ensure that entries between functions in
the same class vanish, as required for the adversary bound in
\cite[Theorem~1]{HoyerLeeSpalek2006}.
Moreover, $\Gamma$ is symmetric and
\be \label{gam}
 \Gamma^2=
 \begin{pmatrix}AA^{\mathsf T}&0\\0&A^{\mathsf T}A\end{pmatrix},
 \qquad
 \|\Gamma\|^2
 =\max\{\|AA^{\mathsf T}\|,\|A^{\mathsf T}A\|\}
 =\|A\|^2.
\ee
For each $(u,q)\in\mathcal U\times\{1,2\}$, define 
\be \label{fr} 
 (A_{u,q})_{ij}
 =a_{ij}\mathbf1_{\{\widetilde f_i(u,q)\ne\widetilde g_j(u,q)\}},
 \qquad 1\le i\le m,\quad 1\le j\le n.
\ee
Define
\be \label{tr}
 \Gamma_{u,q}=
 \begin{pmatrix}0&A_{u,q}\\A_{u,q}^{\mathsf T}&0\end{pmatrix},
 \qquad \|\Gamma_{u,q}\|=\|A_{u,q}\|,
\ee
where the norm identity follows as in \eqref{gam}. If $\widetilde f_i(u,q)\ne\widetilde g_j(u,q)$, then
$f_i(u)\ne g_j(u)$, since equal values have identical encodings.
Hence from \eqref{eq:adversary-restriction} and \eqref{fr} it follows that 
\[
 0\le(A_{u,q})_{ij}\le(A_u)_{ij}, 
\] 
and therefore $\|A_{u,q}\|\le\|A_u\|$.
Since $A\ne0$, some $a_{ij}>0$. Disjointness of $\mathcal X$ and $\mathcal Y$ gives $f_i\ne g_j$,
so their encodings differ at some $(u,q)$ and hence
$(A_{u,q})_{ij}>0$ and therefore $\max_{u,q}\|A_{u,q}\|>0$.

To identify the decision problem in \cite[Theorem~1]{HoyerLeeSpalek2006} with our setup, fix an ordering
of $\mathcal U\times\{1,2\}$ and regard each $\widetilde f$ as a
vector of $2|\mathcal U|$ bits. Set
\[
 S=\{\widetilde f:f\in\mathcal X\cup\mathcal Y\}
   \subseteq\{0,1\}^{2|\mathcal U|},
\]
and define $H:S\to\{0,1\}$ by
\[
 H(\widetilde f)=
 \begin{cases}
  0,& f\in\mathcal X,\\
  1,& f\in\mathcal Y.
 \end{cases}
\]
The encoded classes are disjoint, so $H$ is well-defined, and computing
$H$ is equivalent to distinguishing these classes. The matrix $\Gamma$ in \eqref{gam-mat}
is nonzero, symmetric and entrywise nonnegative. Its diagonal blocks
are zero, so entries between elements of $S$ with the same value of
$H$ vanish. For coordinate $(u,q)$, \eqref{fr} and the block definitions
show that $\Gamma_{u,q}$ has the entries of $\Gamma$ for pairs whose
$(u,q)$th bits differ, and zero entries otherwise. Thus $\Gamma$ is
an adversary matrix for $H$, and $\Gamma_{u,q}$ is its coordinate
restriction, as required by \cite[Theorem~1]{HoyerLeeSpalek2006}. 

By \cite[Theorem~1]{HoyerLeeSpalek2006}, any algorithm distinguishing
the two encoded classes with success probability at least $2/3$
on every function requires
\[
 \Omega\!\left(
 \frac{\|\Gamma\|}{\max_{u,q}\|\Gamma_{u,q}\|}
 \right)
 =\Omega\!\left(
 \frac{\|A\|}{\max_{u,q}\|A_{u,q}\|}
 \right)
\]
bit queries, where we have used \eqref{gam} and \eqref{tr}. Since $\|A_{u,q}\|\le\|A_u\|$ for every $(u,q)$,
this gives the bound in \eqref{eq:positive-adversary-bound}
for bit queries.

Two bit queries, one for each encoded bit, implement $O_f$ exactly.
Thus an algorithm using at most $Q$ value queries gives an algorithm
using at most $2Q$ bit queries with the same success probabilities.
The bit-query lower bound therefore implies
\eqref{eq:positive-adversary-bound}.
\end{proof}

For the marked-site example, the input functions are
$v:[K]\times[D]\to\{0,1,2\}$, represented as tables with
$K$ rows and $D$ columns. Each row is a block, and each column
specifies a site within that block. Let $\mathcal V$ denote the
family of these functions defined in \eqref{eq:marker-table}.
Thus $\mathcal U=[K]\times[D]$ is the index set and
$\Sigma=\{0,1,2\}$ is the set of possible entry values.
The proof of the following lemma constructs the two input classes
and the matrix required by Lemma~\ref{lem:positive-adversary}.

\begin{lemma} 
\label{lem:marker-quantum-lower}
Let $K,D$ be positive integers, $0<\gamma\le1/32$ and
$K\ge4\gamma^{-2}$. Suppose a quantum algorithm accesses $v$ only
through $O_v$ in \eqref{eq:marker-oracle} and returns an estimate
$\widehat m_b$ of $m_b$ in \eqref{eq:block-normalizer} satisfying
\[
 \Pr\bigl(|\widehat m_b-m_b|\le\gamma\bigr)\ge\frac23
 \qquad\text{for every }v\in\mathcal V.
\]
Then this algorithm requires
$\Omega(\sqrt D/\gamma)$ calls to $O_v$ in the worst case.
\end{lemma}

\begin{proof}
Set
\begin{equation}\label{eq:marker-adversary-parameters}
 \ell=\lfloor K/2\rfloor,
 \qquad \Delta=\lceil4\gamma K\rceil.
\end{equation}
Since $K\ge4\gamma^{-2}$, we have $\gamma K\ge1$. Thus
$4\gamma K\le\Delta\le5\gamma K\le5K/32<K/4$, so $\ell+\Delta\le K$.
For $v\in\mathcal V$ and
$i\in[K]$, let $J_i(v)\in[D]$ be the marked column in row $i$
and let $b_i(v)\in\{0,1\}$ be its bit. Define
\[
 \begin{aligned}
  \mathcal X&=\left\{v\in\mathcal V:\sum_{i=1}^K b_i(v)=\ell\right\},\\
  \mathcal Y&=\left\{v\in\mathcal V:\sum_{i=1}^K b_i(v)=\ell+\Delta\right\}.
 \end{aligned}
\]
To construct a table in $\mathcal Y$, mark column $1$ in every row and
assign bit $1$ to the first $\ell+\Delta$ rows and bit $0$ to the rest.
This is possible since $D\ge1$ and $\ell+\Delta\le K$. The same
construction with $\ell$ ones gives a table in $\mathcal X$. Since
$\Delta\ge1$, the classes are disjoint. By \eqref{eq:block-normalizer},
the values of $m_b$ on $\mathcal X$ and $\mathcal Y$ are $\ell/K$
and $(\ell+\Delta)/K$, a distance $\Delta/K\ge4\gamma$ apart.
Comparing $\widehat m_b$ with their midpoint $(\ell+\Delta/2)/K$
therefore distinguishes the classes whenever
$|\widehat m_b-m_b|\le\gamma$, with the same query budget.

Suppose first that $D\ge2$. For $x\in\mathcal X$ and $y\in\mathcal Y$,
write $x\sim y$ if there is a set $I\subseteq[K]$ with $|I|=\Delta$
such that
\[
 \begin{aligned}
  b_i(x)&=0,\quad b_i(y)=1,\quad J_i(y)\ne J_i(x)
     &&(i\in I),\\
  (b_i(y),J_i(y))&=(b_i(x),J_i(x)) &&(i\notin I).
 \end{aligned}
\]
Thus $x\sim y$ means that $y$ is obtained from $x$ by changing exactly
$\Delta$ rows, in each of which the marked bit changes from $0$ to $1$
and the mark moves to a different column.
Enumerate $\mathcal X=\{f_1,\ldots,f_m\}$ and
$\mathcal Y=\{g_1,\ldots,g_n\}$. Define the $m\times n$ matrix $A$ by setting
its $(r,s)$-entry equal to $1$ if $f_r\sim g_s$ and to $0$ otherwise.
Fix $x\in\mathcal X$. To count the tables $y$ with $x\sim y$, choose
$\Delta$ of the $K-\ell$ rows whose marked bit is $0$. In each chosen
row, change the bit to $1$ and move the mark to any of the $D-1$
other columns. Each such choice gives a distinct $y$. For fixed $y$, reverse
the changes in $\Delta$ of its $\ell+\Delta$ rows carrying bit $1$.
Let $d_{\mathcal X}$ denote the number of tables $y\in\mathcal Y$ related
to a fixed $x\in\mathcal X$, and let $d_{\mathcal Y}$ denote the number
of tables $x\in\mathcal X$ related to a fixed $y\in\mathcal Y$.
These counts give the common row sum and common column sum of $A$,
respectively. Counting the choices of rows and the possible new marked
columns in those rows gives
\begin{equation}\label{eq:marker-adversary-degrees}
 d_{\mathcal X}=\binom{K-\ell}{\Delta}(D-1)^\Delta,
 \qquad
 d_{\mathcal Y}=\binom{\ell+\Delta}{\Delta}(D-1)^\Delta.
\end{equation}
For a matrix $M=(M_{ij})$, define 
\begin{equation}\label{eq:matrix-row-column-norms}
 \|M\|_1=\max_j\sum_i |M_{ij}|,\qquad
 \|M\|_\infty=\max_i\sum_j |M_{ij}|.
\end{equation}
Thus $\|A\|_1=d_{\mathcal Y}$ and $\|A\|_\infty=d_{\mathcal X}$.
For $z\in\mathbb R^n$, each coordinate $(Az)_r$ is the sum of the
$d_{\mathcal X}$ entries $z_s$ for which $a_{rs}=1$. Applying
Cauchy--Schwarz to each row and then using the column sums gives
\[
 \|Az\|_2^2
 \le d_{\mathcal X}\sum_{r=1}^m\sum_{s:\,a_{rs}=1}|z_s|^2
 =d_{\mathcal X}d_{\mathcal Y}\|z\|_2^2.
\]
Taking $z=(1,\ldots,1)$ gives equality in every row, since all
summands are equal. Hence
\begin{equation}\label{eq:marker-full-matrix-norm}
 \|A\|=\sqrt{d_{\mathcal X}d_{\mathcal Y}}.
\end{equation}

Fix a queried site $u=(i,j)\in[K]\times[D]$. Consider tables
$x\in\mathcal X$ and $y\in\mathcal Y$ with $x\sim y$, and let $I$ be
the set of rows changed from $x$ to $y$. Then $x(i,j)\ne y(i,j)$
precisely when $i\in I$ and $j$ is either $J_i(x)$ or $J_i(y)$. Accordingly, decompose $A_u$ from
\eqref{eq:adversary-restriction} into $A_u^{\rm old}+A_u^{\rm new}$,
where
\[
 (A_u^{\rm old})_{rs}=a_{rs}\mathbf1_{\{f_r(u)=1,\,g_s(u)=0\}},
 \qquad
 (A_u^{\rm new})_{rs}=a_{rs}\mathbf1_{\{f_r(u)=0,\,g_s(u)=2\}}.
\]
The two indicators above allow nonzero entries only for the value
pairs $(f_r(u),g_s(u))=(1,0)$ and $(0,2)$. Thus, after omitting
zero rows and columns, $A_u$ has the block form
\[
 \begin{array}{c|cc}
          & g_s(u)=0 & g_s(u)=2 \\ \hline
 f_r(u)=1 & B & 0 \\
 f_r(u)=0 & 0 & C
 \end{array}
\]
Here $B$ and $C$ are the remaining blocks of $A_u^{\rm old}$ and
$A_u^{\rm new}$, respectively. A vector $(v,w)$ in these column
coordinates is sent to $(Bv,Cw)$, so
\[
 \|Bv\|_2^2+\|Cw\|_2^2
 \le \max\{\|B\|^2,\|C\|^2\}\,(\|v\|_2^2+\|w\|_2^2).
\]
Taking $w=0$ or $v=0$ shows that $\|A_u\|$ is at least each block norm.
Hence
\begin{equation}\label{eq:marker-block-norm}
 \|A_u\|=\max\{\|A_u^{\rm old}\|,\|A_u^{\rm new}\|\}.
\end{equation}

Fix a table $x\in\mathcal X$ whose marked bit in row $i$ is $0$.
To obtain a related table $y\in\mathcal Y$, we change $\Delta$ of the
$K-\ell$ rows of $x$ with marked bit $0$. The fraction of these row
sets containing $i$ is
$\binom{K-\ell-1}{\Delta-1}/\binom{K-\ell}{\Delta}=\Delta/(K-\ell)$.
Conversely, for a fixed table $y\in\mathcal Y$ with $b_i(y)=1$, we
choose $\Delta$ of its $\ell+\Delta$ rows with marked bit $1$, so the
fraction containing $i$ is $\Delta/(\ell+\Delta)$. When $j$ is the old
marked column, the forward choice of a new column is free, while the
reverse choice of the old column is fixed. When $j$ is the new
column, the roles are reversed. These counts and \eqref{eq:marker-adversary-degrees}
give the maximum row sums and maximum column sums defined in \eqref{eq:matrix-row-column-norms}:
\[
\begin{array}{c|cc}
 M & \|M\|_\infty & \|M\|_1 \\ \hline
 A_u^{\rm old}
 &\dfrac{d_{\mathcal X}\Delta}{K-\ell}
 &\dfrac{d_{\mathcal Y}\Delta}{(\ell+\Delta)(D-1)}\\[1.2ex]
 A_u^{\rm new}
 &\dfrac{d_{\mathcal X}\Delta}{(K-\ell)(D-1)}
 &\dfrac{d_{\mathcal Y}\Delta}{\ell+\Delta}
\end{array}
\]
The product $\|M\|_1\|M\|_\infty$ is the same for both blocks.
Applying $\|M\|^2\le\|M\|_1\|M\|_\infty$ to each block and taking
the maximum as in \eqref{eq:marker-block-norm} gives
\begin{equation}\label{eq:marker-query-norm}
 \|A_u\|\le
 \sqrt{\frac{d_{\mathcal X}d_{\mathcal Y}\Delta^2}
 {(K-\ell)(\ell+\Delta)(D-1)}}.
\end{equation}
Substituting \eqref{eq:marker-query-norm} and
\eqref{eq:marker-full-matrix-norm} into
Lemma~\ref{lem:positive-adversary} gives a query lower bound of
\[
 \Omega\!\left(
 \frac{\sqrt{(K-\ell)(\ell+\Delta)(D-1)}}{\Delta}\right).
\]
Since $K-\ell,\ell+\Delta\ge K/2$, $D-1\ge D/2$ and
$\Delta\le5\gamma K$, this yields $\Omega(\sqrt D/\gamma)$.

For $D=1$, the marked position in each block is fixed. Define
$x\sim y$ by the same conditions with $J_i(y)\ne J_i(x)$ omitted,
so only the $\Delta$ bits change. The row and column sums of $A$
are now $\binom{K-\ell}{\Delta}$ and $\binom{\ell+\Delta}{\Delta}$.
For a fixed queried block, the maximum row and column sums of $A_u$
are respectively these sums multiplied by $\Delta/(K-\ell)$ and
$\Delta/(\ell+\Delta)$.
The norm calculation above and
\eqref{eq:positive-adversary-bound} therefore give
\[
 \Omega\!\left(\frac{\sqrt{(K-\ell)(\ell+\Delta)}}{\Delta}\right)
 =\Omega(1/\gamma).
\]
\end{proof}

\begin{proof}[Proof of Theorem~\ref{thm:oracle-separation}]
By \eqref{eq:block-normalizer}, $\eta_1(F)=L+(R/c_D)m_b$.
Hence $\widehat m_b=(c_D/R)(\widehat V-L)$ estimates $m_b$ to
accuracy $\gamma :=c_D\delta$ whenever $\widehat V$ estimates $\eta_1(F)$
to accuracy $\eps=R\delta$. By \eqref{eq:marker-background},
$1\le c_D\le5/4$. Combining $\gamma=c_D\delta$ with
$0<\delta\le1/40$ and $K\delta^2\ge4$ gives
\begin{equation}\label{eq:marker-classical-tolerance}
 0<\gamma\le1/32,\qquad K\gamma^2\ge4,\qquad
 \delta\le\gamma\le5\delta/4.
\end{equation}
Lemma~\ref{lem:marker-quantum-lower} requires $\Omega(\sqrt D/\gamma)$
calls to $O_v$ in the worst case to estimate $m_b$ within $\gamma$.
Since the rescaling uses no queries and preserves the success probability,
the worst-case query cost for estimating $\eta_1(F)$ within $\eps$ satisfies
$Q_{K,D}(\delta)=\Omega(\sqrt D/\delta)$.

To prove the upper bound in \eqref{eq:optimal-oracle}, we construct a
quantum algorithm that uses $O(\sqrt D/\delta)$ calls to $O_v$ on every
run and, for every admissible table $v$, estimates $\eta_1(F)$ to within
$\eps=R\delta$ with probability at least $2/3$. The general bound
\eqref{eq:K2-noscale} allows logarithmic factors. Here we attain the
matching rate by estimating the fraction of entries equal to $2$.
Let $\mathcal A_v$ be the preparation circuit for
the test $v(i,j)=2$. It first prepares the address register
in the uniform superposition
\[
 \frac{1}{\sqrt{KD}}\sum_{i=1}^K\sum_{j=1}^D\ket{i,j},
\]
where $\ket{i,j}$ labels the site in row $i$, column $j$. Each site
has amplitude $1/\sqrt{KD}$, so measuring the address would return
any given pair $(i,j)$ with probability $1/(KD)$. With the address
still in this state, the circuit queries $O_v$ in \eqref{eq:marker-oracle},
records whether $v(i,j)=2$ in a separate qubit, and queries $O_v$
again to clear the value register.
Thus $\mathcal A_v$ and its inverse each use two queries. Omitting the
cleared register, the resulting state is
\[
 \mathcal A_v\ket{0}
 =\frac{1}{\sqrt{KD}}\sum_{i=1}^K\sum_{j=1}^D
   \ket{i,j}\ket{\mathbf1_{\{v(i,j)=2\}}}.
\]
Let $p$ be the probability of observing $1$ in the last qubit.
By \eqref{eq:marker-table}, row $i$ has one marked site, $(i,J_i)$,
whose value is $1+b_i$. Thus this site contributes to $p$ exactly
when $b_i=1$. Its squared amplitude is $1/(KD)$, so by the Born rule
row $i$ contributes $b_i/(KD)$ to $p$. Summing over the rows and
using \eqref{eq:block-normalizer} gives
\begin{equation}\label{eq:marker-counting-probability}
 p=\frac{1}{KD}\sum_{i=1}^K b_i=\frac{m_b}{D}\le\frac1D.
\end{equation}
To estimate $p$, amplitude estimation starts from $\mathcal A_v\ket{0}$
and treats a $1$ in the last qubit as success. With iteration
parameter $M$, it uses $O(M)$ Grover iterations, each using
$\mathcal A_v$ and its inverse once, so the query cost is $O(M)$. By
\cite[Theorem~12]{BHMT2002}, the resulting estimate $\widehat p$ satisfies
\begin{equation}\label{eq:marker-counting-error}
 |\widehat p-p|
 \le\frac{2\pi\sqrt{p(1-p)}}{M}+\frac{\pi^2}{M^2}, 
\end{equation}
with probability at least $8/\pi^2>2/3$.

Choose $M=\lceil4\pi\sqrt D/\delta\rceil$. On the event in
\eqref{eq:marker-counting-error}, $p\le1/D$ gives
\[
 |\widehat p-p|\le\frac{2\pi}{M\sqrt D}+\frac{\pi^2}{M^2}
 \le\frac{\delta}{2D}+\frac{\delta^2}{16D}<\frac{\delta}{D}.
\]
By \eqref{eq:block-normalizer} and \eqref{eq:marker-counting-probability},
$\eta_1(F)=L+(RD/c_D)p\in[L,U]$. Set $v_*=L+(RD/c_D)\widehat p$. Return $v_*$ if it lies in
$[L,U]$, and otherwise return the nearest endpoint. Thus
$\widehat V=\min\{U,\max\{L,v_*\}\}$. Since $\eta_1(F)\in[L,U]$,
this choice gives $|\widehat V-\eta_1(F)|\le |v_*-\eta_1(F)|$.
Hence on the same event
\[
 |\widehat V-\eta_1(F)|\le (RD/c_D)|\widehat p-p|
 <R\delta/c_D=\eps/c_D\le\eps,
\]
where $\delta=\eps/R$ by \eqref{eq:normalized-parameters} and
$c_D\ge1$ by \eqref{eq:marker-background}.
This gives success probability at least $8/\pi^2$ with $O(M)$ queries
on every run. Together with our choice of $M=\lceil4\pi\sqrt D/\delta\rceil$ and the lower bound and the valid choice $K_2=D$ from
Lemma~\ref{lem:marker-moments}, this proves \eqref{eq:optimal-oracle}.
\end{proof}

\section{Proof of Lemma~\ref{lem:path-preparation} and Proposition~\ref{prop:IS}}
\label{sec-pf-lem}

\begin{proof}[Proof of Lemma~\ref{lem:path-preparation}]
Let $n_\chi=\lceil\log_2N\rceil$ and define
\[
 A_{\rm path}=U_{T-1}\cdots U_0U_\mu,
\]
where $U_\mu$ acts on the first state register and $U_s$ acts on
registers $s,s+1$, each extended by the identity on the remaining
registers. For $0\le t\le T$, applying $U_\mu$ and the first $t$
transitions to the all-zero state gives
\[
 \sum_{(x_0,\ldots,x_t)\in\chi^{t+1}}
 \sqrt{\mu(x_0)}\prod_{s=0}^{t-1}\sqrt{P_s(x_s,x_{s+1})}
 \ket{x_0}\cdots\ket{x_t}\otimes\ket{0^{(T-t)n_\chi}}.
\]
This follows by induction
from \eqref{eq:transition-unitaries}: for $t<T$, $U_t$ leaves $\ket{x_t}$
unchanged and appends the next state with amplitude
$\sqrt{P_t(x_t,x_{t+1})}$. Taking $t=T$ and using
\eqref{eq:reference-path-law} proves \eqref{eq:path}.

The product for $A_{\rm path}$ uses each supplied circuit once. Its
adjoint uses their inverses in reverse order, so both costs are at most
$c_\mu+\sum_{t<T}c_t$ by Assumption~\ref{assum:rotation-access}.
\end{proof}

\begin{proof}[Proof of Proposition~\ref{prop:IS}]
Let $f=(F-L)/R$, $m=\eta_T(f)$ and $\delta=\eps/R$ as in
\eqref{eq:normalized-parameters}. For $n$ independent paths
$\mathbf X^{(i)}$ with law $\Pp$ as in \eqref{eq:reference-path-law}, define $W_i=W(\mathbf X^{(i)})$ and
$f_i=f(\mathbf X^{(i)})$. The classical self-normalized estimator is given by 
\begin{equation}\label{eq:classical-self-normalized-estimator}
 M_n=\frac{\sum_{i=1}^n W_i f_i}{\sum_{i=1}^n W_i}.
\end{equation}
By \eqref{r1}, each $W_i$ is a product of positive exponentials.
The payoff rescaling in \eqref{eq:payoff-rescaling} gives $0\le f_i\le1$.
Thus $M_n$ is a weighted average of values in $[0,1]$.
By \eqref{eq:relative-second-moment} and the mean-square bound in
\cite[Theorem~2.1]{AgapiouEtAl2017} we get 
\begin{equation}\label{eq:classical-self-normalized-mse}
 \E[(M_n-m)^2]\le\frac{4\kappa_2}{n}\le\frac{4K_2}{n}.
\end{equation}
For $n=\lceil64K_2/\delta^2\rceil$, Markov's inequality gives
$\Pr(|M_n-m|>\delta/2)\le16K_2/(n\delta^2)\le1/4$.

Choose $k$ to be the smallest odd integer satisfying
$k\ge 8\log(1/\beta)$. Draw $k$ independent batches of $n$ paths and
compute one estimate from \eqref{eq:classical-self-normalized-estimator}
per batch. Let $M_*$ be the median of the $k$ batch estimates. If $|M_*-m|>\delta/2$, at least
$(k+1)/2$ estimates lie outside $[m-\delta/2,m+\delta/2]$.
Each batch fails with probability at most $1/4$, independently of the
others. Hoeffding's inequality therefore gives
\[
 \Pr(|M_*-m|>\delta/2)\le e^{-2k(1/2-1/4)^2}=e^{-k/8}\le\beta,
\]
as in the proof of \cite[Theorem~2]{LugosiMendelson2019}.
Thus by \eqref{eq:payoff-recovery} $\widehat V=L+RM_*\in[L,U]$ has error at most $R\delta/2<\eps$
with probability at least $1-\beta$.
The $nk=O(K_2R^2\eps^{-2}\log(2/\beta))$ paths each require one
evaluation of $W$ and $F$.
\end{proof}

\section{Proof of Proposition~\ref{prop:marker-classical-optimality}}
\label{proof:prop:marker-classical-optimality}

\begin{proof}
For $\widehat V=L+(R/c_D)\widehat m$, \eqref{eq:block-normalizer} gives
$|\widehat V-\eta_1(F)|=(R/c_D)|\widehat m-m_b|$.
Set $\gamma=c_D\delta$. Since $\delta=\eps/R$ by
\eqref{eq:normalized-parameters}, the error in $\widehat V$ is at most
$\eps$ if and only if the error in $\widehat m$ is at most $\gamma$.
The bounds on $\gamma$ in \eqref{eq:marker-classical-tolerance} apply under the same hypotheses.

For the upper bound, draw $s=\lceil\log(6)/(2\gamma^2)\rceil$ row
indices $I_1,\ldots,I_s$ independently and uniformly from $[K]$.
For each sampled row $I_j$, query its entries until the oracle returns a
nonzero value $v_j$. By \eqref{eq:marker-table}, $v_j=1+b_{I_j}$,
so at most $D$ queries recover the bit $b_{I_j}=v_j-1$.
The algorithm computes
\[
 \widehat m=\frac1s\sum_{j=1}^s(v_j-1)=\frac1s\sum_{j=1}^s b_{I_j}.
\]
Fix the table. Since $I_j$ is uniform on $[K]$, the probability that
$b_{I_j}=1$ is the fraction of rows with bit $1$, namely
$\Pr(b_{I_j}=1)=K^{-1}\sum_{i=1}^K b_i=m_b$. Thus the sampled bits are independent
Bernoulli random variables with parameter $m_b$. Hoeffding's
inequality~\cite[Theorem~2]{Hoeffding1963} gives
$\Pr(|\widehat m-m_b|>\gamma)\le2e^{-2s\gamma^2}\le1/3$.
Since $\widehat m\in[0,1]$ and $c_D\ge1$, $\widehat V\in[L,U]$.
This proves the upper bound of $sD=O(D/\delta^2)$ queries.

For the lower bound, we choose two distributions on the tables in
\eqref{eq:marker-table}, following the testing argument of
\cite[Section~3]{CanettiEvenGoldreich1995}. For each sign
$\theta\in\{-,+\}$, we generate a table as follows. In each row $i$, draw
the marked column $J_i$ uniformly from $[D]$ and, independently, draw
$b_i$ from the Bernoulli distribution with parameter $p_\theta$, where
$p_\pm=1/2\pm4\gamma$. Make these draws independently across rows.
Place $1+b_i$ in column $J_i$ of row $i$ and zero elsewhere in that
row. By the hypothesis of the proposition, the algorithm succeeds with
probability at least $2/3$ on every admissible table, and hence under
each of these two input distributions.

Fix a randomized algorithm that makes at most $n$ queries on every run. Given the seed of the algorithm and the previous answers, in each query the algorithm either stops or selects a row $i$ and a column $j$ and
receives the value $v(i,j)$.  The transcript of the algorithm records the seed and each queried pair $(i,j)$ and its
answer. Let $\mathsf P_-$ and $\mathsf P_+$ denote the laws of this
record when the table is drawn under the $-$ and $+$ distributions, respectively.

Once a query in row $i$
returns a nonzero value, every other entry in that row is known to be
zero by \eqref{eq:marker-table}. Now suppose the algorithm has queried
$r$ distinct columns in row $i$ and received only zeros. Each such
query is a miss and rules out that column as $J_i$, whatever the value
of $b_i$. Under either input law, $J_i$ was chosen uniformly and
independently of $b_i$ and of the other rows. Hence, given the
transcript so far, each of the $D-r$ remaining columns has probability
$1/(D-r)$ of being marked, and $b_i$ still has Bernoulli parameter
$p_\theta$ under input law $\theta$. 

Let $H$ be the number of distinct rows in which a query returns a
nonzero value. For $t=1,\ldots,n$, let $A_t=1$ if query $t$ finds
a marked entry for the first time in its row after fewer than $D/2$
distinct misses in that row. Set $A_t=0$ otherwise, including when
the algorithm has already stopped. If there have been $r<D/2$ such
misses, a query to a new column in that row finds the mark with
conditional probability $1/(D-r)\le 2/D$. Consequently, $\Pr(A_t=1)\le2/D$,
and the expected number of these discoveries is
$\E[\sum_{t=1}^n A_t]=\sum_{t=1}^n\Pr(A_t=1)\le 2n/D$.
Let $h$ be the number of rows in which the marked entry is first found
after at least $D/2$ distinct misses. These rows account for at least
$hD/2$ queries, because each miss occurs in only one row. The algorithm
makes at most $n$ queries, so $hD/2\le n$ and $h\le 2n/D$ on every run.
Since $H=\sum_{t=1}^n A_t+h$, taking expectations under either input law gives
\begin{equation}\label{eq:discovered-bits}
 \E[H]\le \frac{2n}{D}+\frac{2n}{D}=\frac{4n}{D}.
\end{equation}

Next, we compare the two transcript laws $\mathsf P_-$ and $\mathsf P_+$ through their relative entropy
$D_{\rm KL}(\mathsf P_-\|\mathsf P_+)
=\E_-[\log(d\mathsf P_-/d\mathsf P_+)]$.
For a single row, the corresponding bit laws are
$\mathrm{Bernoulli}(p_-)$ and $\mathrm{Bernoulli}(p_+)$.
Their relative entropy is
\[
 d_{\rm KL}(p_-\|p_+)
 =p_-\log\frac{p_-}{p_+}+(1-p_-)\log\frac{1-p_-}{1-p_+}.
\]
At each step, the algorithm uses its seed and the previous queries 
and answers to decide whether to stop or to continue sampling and which pair
$(i,j)$ to query next. The lower bound that we derive applies to every such rule.
Suppose column $j$
has not been queried in row $i$, and the previous queries in that row
have returned zero at $r$ distinct columns. Under either input law,
the marked column $J_i$ is then uniform among the $D-r$ remaining
columns. Thus $a=1/(D-r)$ is the conditional probability that $j=J_i$.
If $j\ne J_i$, the answer is $0$. If $j=J_i$, the answer is $1+b_i$.
Consequently, under law $\theta\in\{-,+\}$, the conditional probabilities
of answers $0,1,2$ are $1-a$, $a(1-p_\theta)$ and $ap_\theta$, respectively.
A zero answer has the same probability under both laws, so its term
in the relative entropy is zero. For each of the two nonzero answers,
the factor $a$ cancels in the likelihood ratio. Thus the relative
entropy between the two conditional laws of the next answer is given by 
\be \label{fg}
 a(1-p_-)\log\frac{1-p_-}{1-p_+}
 +ap_-\log\frac{p_-}{p_+}
 =a\,d_{\rm KL}(p_-\|p_+).
\ee

We now compute the likelihood ratio of a complete transcript. Fix the
seed, which has the same law in both experiments. The probability of
the recorded answers is the product of their successive conditional
probabilities, since the seed and previous answers determine each
query and the stopping decision. A miss has the same conditional probability under both
laws. A query whose answer is already known returns that answer with
probability one under both laws. These factors cancel in the ratio.

Only the first discovery in each row contributes a factor. If it
reveals a bit equal to $1$, the ratio is
$(ap_-)/(ap_+)=p_-/p_+$. If it reveals a bit equal to $0$, the ratio
is $(1-p_-)/(1-p_+)$ as described in \eqref{fg}. Let $H_1$ and $H_0$ count the discovered rows
with bits $1$ and $0$ (i.e. the query returns $2$ and $1$),
respectively, so $H=H_1+H_0$. Taking the
logarithm of the product gives
\be \label{df} 
 \log\frac{d\mathsf P_-}{d\mathsf P_+}
 =H_1\log\frac{p_-}{p_+}
  +H_0\log\frac{1-p_-}{1-p_+}.
\ee

To take the expectation under $\mathsf P_-$, consider one row $i$.
Changing only $b_i$ leaves every answer before the first hit in row
$i$ unchanged. The algorithm therefore reaches that hit in both
cases or in neither. Thus the event that row $i$ is discovered is
independent of $b_i$. Under $\mathsf P_-$, the probability of
discovering row $i$ with bit $1$ is consequently $p_-$ times the
probability of discovering that row. Summing over $i$ gives
$\E_-[H_1]=p_-\E_-[H]$ and $\E_-[H_0]=(1-p_-)\E_-[H]$.
Substituting these expectations in \eqref{df} gives 
\begin{equation}\label{eq:marker-transcript-entropy}
 D_{\rm KL}(\mathsf P_-\|\mathsf P_+)
 =\E_-[H]\,d_{\rm KL}(p_-\|p_+)\le1024n\gamma^2/D, 
\end{equation}
where for the last inequality we used \eqref{eq:discovered-bits} which gives $\E_-[H]\le4n/D$ together with the following bound. With $x=8\gamma\le1/4$, the one-bit relative entropy is
$x\log((1+x)/(1-x))\le4x^2=256\gamma^2$.  

To obtain a lower bound on the relative entropy in
\eqref{eq:marker-transcript-entropy}, recall that under either input law,
the bits $b_1,\ldots,b_K$ are independent Bernoulli random variables
with parameter $p_\pm$. By the definition of $m_b$ in
\eqref{eq:block-normalizer}, Hoeffding's inequality gives
\begin{equation}\label{eq:marker-bit-concentration}
 \Pr(|m_b-p_\pm|>\gamma)
 \le 2e^{-2K\gamma^2}\le 2e^{-8}<1/12,
\end{equation}
where we used $K\gamma^2\ge4$ from
\eqref{eq:marker-classical-tolerance}. By the hypothesis of the proposition,
for each fixed table $v$ we have
$\Pr(|\widehat m-m_b|\le\gamma\mid v)\ge2/3$. Combining this
with \eqref{eq:marker-bit-concentration}, the union bound gives 
\[
 |\widehat m-p_\pm|
 \le |\widehat m-m_b|+|m_b-p_\pm|
 \le2\gamma
\]
with probability at least $1-1/3-1/12=7/12$.  
Since $p_\pm=1/2\pm4\gamma$, comparing $\widehat m$ with $1/2$
therefore identifies the input law on this event. For $A=\{\widehat m>1/2\}$ this yields
\[
 \TV(\mathsf P_-,\mathsf P_+)\ge\mathsf P_+(A)-\mathsf P_-(A)
 \ge 7/12-5/12=1/6.
\]
Pinsker's inequality gives
\[
 D_{\rm KL}(\mathsf P_-\|\mathsf P_+)
 \ge 2\TV(\mathsf P_-,\mathsf P_+)^2
 \ge 2(1/6)^2=1/18.
\]
Combining this with \eqref{eq:marker-transcript-entropy} yields
$n\ge D/(18432\gamma^2)=\Omega(D/\delta^2)$. Since $K_2=D$ and
$\delta=\eps/R$, the two bounds prove \eqref{eq:optimal-oracle-classical}.
\end{proof}

\section{Proof of Theorem~\ref{thm:published-sabr}}
\label{app:finance}\label{sec:finance}

\subsection{Conditional payoff and grid corrections}

For the normal SABR dynamics \eqref{eq:published-sabr}, conditioning on
the volatility noise $W$ reduces the continuous-average call to two
volatility integrals.
Define $k(t)=1-t/\tau$. Substituting \eqref{eq:published-sabr} into the
average in \eqref{eq:sabr-contract} and applying stochastic Fubini gives
\be \label{tt}
 \overline F=F_0+\rho\int_0^\tau k(t)\sigma_t\,dW_t
       +\sqrt{1-\rho^2}\int_0^\tau k(t)\sigma_t\,dZ_t.
\ee
Since $d\sigma_t=\nu\sigma_t\,dW_t$ and $k(\tau)=0$, integration by
parts gives $\int_0^\tau k(t)\sigma_t\,dW_t
=(\tau^{-1}\int_0^\tau\sigma_t\,dt-\sigma_0)/\nu$.
Define
\begin{equation}\label{eq:sabr-volatility-integrals}
 I=\int_0^\tau \sigma_t\,dt,\qquad
 J=\int_0^\tau k(t)^2\sigma_t^2\,dt.
\end{equation}
Conditional on $W$, the integral with respect to $Z$ in \eqref{tt} is centred Gaussian. Consequently, 
\begin{equation}\label{eq:sabr-mv}
 \overline F\mid W\sim N(m,v),\qquad
 m=F_0+\frac{\rho}{\nu}\left(\frac I\tau-\sigma_0\right),
 \qquad v=(1-\rho^2)J.
\end{equation}
At $\rho=\pm1$ this law is the point mass at $m$.
Let $\Phi$ and $\phi$ denote the standard normal distribution and density,
and set
\begin{equation}\label{eq:normal-call}
 C_s(z)=z\Phi(z/s)+s\phi(z/s),\quad s>0,\qquad C_0(z)=z_+.
\end{equation}
Define $G(m,v)=C_{\sqrt v}(m-K)$. The conditional expected payoff is
$Y:=\E[(\overline F-K)_+\mid W]$, so from \eqref{eq:sabr-contract} and \eqref{eq:sabr-mv} we get 
\begin{equation}\label{eq:sabr-conditional-price}
 Y=G(m,v),\qquad P=e^{-r\tau}\E[Y].
\end{equation}
Divide $[0,\tau]$, where $\tau$ is the option maturity, into $N\ge1$
equal intervals. Set $h=\tau/N$ and $t_j=jh$ for $j=0,\ldots,N$.
Approximate the integrals $I$ and $J$ in \eqref{eq:sabr-volatility-integrals}
by sums over the left endpoints $t_0,\ldots,t_{N-1}$:
\begin{equation}\label{eq:sabr-quadrature}
 I_h=h\sum_{j=0}^{N-1}\sigma_{t_j},\qquad
 J_h=h\sum_{j=0}^{N-1}k(t_j)^2\sigma_{t_j}^2.
\end{equation}
Substituting these sums into \eqref{eq:sabr-mv} gives the approximating conditional parameters
\begin{equation}\label{eq:sabr-grid-parameters}
 m_h=F_0+\frac\rho\nu\left(\frac{I_h}\tau-\sigma_0\right),
 \qquad v_h=(1-\rho^2)J_h.
\end{equation}

At level $\ell=0,1,\ldots$, we use the uniform grid above with $N=2^\ell$
intervals in \eqref{eq:sabr-quadrature}. Its step size is $h_\ell=\tau/N=\tau2^{-\ell}$, and the grid
payoff is given by
\begin{equation}\label{eq:sabr-level-payoff}
 Y_\ell:=G(m_{h_\ell},v_{h_\ell})
 =\E\bigl[(m_{h_\ell}+\sqrt{v_{h_\ell}}\,\xi-K)_+\mid W\bigr],
\end{equation}
where $\xi$ is standard normal and independent of $W$.
For $\ell\ge1$, evaluate $Y_\ell$ on the fine grid of step $h_\ell$ and
$Y_{\ell-1}$ on the coarse grid of step $h_{\ell-1}=2h_\ell$.
Use the same path of $W$ for both payoffs, taking every second fine
grid point for the coarse grid. Define the corrections
\begin{equation}\label{eq:sabr-corrections}
 D_0:=Y_0,\qquad D_\ell:=Y_\ell-Y_{\ell-1}\quad(\ell\ge1).
\end{equation}
Their means telescope to $\sum_{\ell=0}^L\E[D_\ell]=\E[Y_L]$.
For a random variable $X$ with finite $q$th moment, write
$\|X\|_q=(\E[|X|^q])^{1/q}$ for $1\le q<\infty$. In particular,
$\|D_\ell\|_2$ is the root mean square of the correction.

\subsection{Quantum and classical cost bounds}

The cost bounds in the following propositions apply to any real random variables $Y_\ell\in L^1$
and $D_\ell\in L^2$ for $\ell\ge0$ which satisfy the assumptions below. Let $p\in\mathbb R$ denote the
target mean, which is $\E[Y]$ in the SABR example. For a known
constant $C\ge0$, assume
\begin{equation}\label{eq:multilevel-corrections}
\begin{aligned}
 \lim_{\ell\to\infty}\E[Y_\ell]&=p,\qquad \E[D_0]=\E[Y_0],\\
 \E[D_\ell]&=\E[Y_\ell]-\E[Y_{\ell-1}]\quad(\ell\ge1),\\
 \|D_\ell\|_2&\le C2^{-\ell}\quad(\ell\ge0).
\end{aligned}
\end{equation}
For each $\ell\ge0$ and $0<\eta<1/2$, suppose that there exists a circuit that evaluates an approximation $\widetilde D_{\ell,\eta}$ of $D_\ell$ such that 
\begin{equation}\label{eq:multilevel-surrogate}
 \|\widetilde D_{\ell,\eta}-D_\ell\|_2\le\eta.
\end{equation}
The quantum input operations are coherent seed preparation, reversible
evaluation, their inverses and controlled versions, comparisons,
interval rotations and reflections.

Fix $0<\delta<1/2$, define $C_*=\max\{1,C\}$ and choose
\begin{equation}\label{eq:multilevel-budgets}
 L=\left\lceil\log_2\frac{16C_*}{\delta}\right\rceil,
 \qquad
 \eta_\ell=\min\left\{2^{-\ell},
                         \frac{\delta}{16(L+1)}\right\}.
\end{equation}
Let $\widetilde D_\ell=\widetilde D_{\ell,\eta_\ell}$ and
$\widetilde p_L=\sum_{\ell=0}^L\E[\widetilde D_\ell]$.
By \eqref{eq:multilevel-corrections} and \eqref{eq:multilevel-budgets} we get 
\begin{equation}\label{eq:multilevel-truncation-bias}
 |p-\E[Y_L]|\le\sum_{\ell>L}\|D_\ell\|_2
 \le C\sum_{\ell>L}2^{-\ell}=C2^{-L}\le \frac{\delta}{16}.
\end{equation}
The bounds in \eqref{eq:multilevel-corrections}, \eqref{eq:multilevel-surrogate} and \eqref{eq:multilevel-budgets} also give
\begin{equation}\label{eq:multilevel-surrogate-moments}
 \sum_{\ell=0}^L|\E[\widetilde D_\ell-D_\ell]|
 \le\sum_{\ell=0}^L\eta_\ell\le \frac{\delta}{16},
 \qquad
 \|\widetilde D_\ell\|_2
 \le C2^{-\ell}+\eta_\ell\le 2C_*2^{-\ell}.
\end{equation}
Consequently $|\widetilde p_L-p|\le\delta/8$.

\begin{proposition} 
\label{prop:multilevel-quantum}
Assume that \eqref{eq:multilevel-corrections}--\eqref{eq:multilevel-surrogate} hold, 
and suppose each quantum input operation costs
$O(c2^\ell(1+\ell+\log(1/\eta))^a)$ gates
for fixed constants $c>0$ and $a\ge0$, uniformly for integers $\ell\ge0$ and $0<\eta<1/2$.
Then, for fixed $C$ and any $0<\delta,\beta<1/2$, there exists an estimator $\widehat p^{\rm q}$
with $\Pr(|\widehat p^{\rm q}-p|\le\delta)\ge1-\beta$
that uses $\widetilde O(c\delta^{-1}\log(2/\beta))$ quantum gates.
\end{proposition}

\begin{proof}
Set $L$ as in \eqref{eq:multilevel-budgets} and let
$t=\frac{\delta}{16(L+1)}$. At level $\ell$, use Montanaro's bounded-variance
quantum mean estimator \cite[Algorithm~3 and Theorem~2.5]{Montanaro2015}
to estimate $\E[\widetilde D_\ell]$ to additive accuracy $t/2$.
By \eqref{eq:multilevel-surrogate-moments}, a valid standard deviation
bound is $\max\{2C_*2^{-\ell},t\}$, which satisfies
$t/2<4\max\{2C_*2^{-\ell},t\}$ as required. The output $\widehat\mu_\ell$ of one run satisfies
\[
 \Pr\!\left(\left|\widehat\mu_\ell-\E[\widetilde D_\ell]\right|
             \le \frac{t}{2}\right)\ge \frac23.
\]
Each run uses at most $\widetilde O(1+2C_*2^{-\ell}/t)$ input operations. Take the median of
$O(\log(2(L+1)))$ independent runs of this algorithm and round it to accuracy $t/2$.
By \cite[Lemma~2]{AnEtAl2021}, the resulting $\widehat d_\ell$
estimates $\E[\widetilde D_\ell]$ to error $t$ with failure probability
at most $1/[8(L+1)]$.

With probability at least $7/8$ all levels succeed. On this event the
sum of the estimates differs from $\widetilde p_L$ by at most
$(L+1)t=\delta/16$. The truncation error $|p-\E[Y_L]|$ is at most
$\delta/16$ by \eqref{eq:multilevel-truncation-bias}. The finite precision
error $|\E[Y_L]-\widetilde p_L|$ is at most $\delta/16$ by
\eqref{eq:multilevel-surrogate-moments}, since the correction means
sum to $\E[Y_L]$, hence the total error is bounded by $\delta/4$. 
 
Under the equal allocation of error used in the proof of
\cite[Theorem~2, case~(b)]{AnEtAl2021}, the gate count for this estimate
is bounded, up to logarithmic factors, by
\begin{equation}\label{eq:multilevel-quantum-work}
 c\sum_{\ell=0}^L2^\ell\left(1+\frac{2C_*2^{-\ell}}{t}\right)
 =O\left(c2^L+\frac{cC_*(L+1)^2}{\delta}\right).
\end{equation}
Here $2^L<32C_*/\delta$ and $L=O(\log(1/\delta))$ for fixed $C$.

A single estimate is within $\delta/4$ of $p$ with probability at
least $7/8$. Taking the median of $O(\log(2/\beta))$ independent
estimates gives failure probability at most $\beta$
\cite[Lemma~2]{AnEtAl2021}. This multiplies the cost of one estimate
by $O(\log(2/\beta))$.
\end{proof}

We now present the classical analogue of Proposition~\ref{prop:multilevel-quantum}.
\begin{proposition} 
\label{prop:multilevel-classical}
Assume \eqref{eq:multilevel-corrections}--\eqref{eq:multilevel-surrogate}
and suppose a sample of $\widetilde D_{\ell,\eta}$ can be generated
and evaluated in $O(c2^\ell(1+\ell+\log(1/\eta))^a)$
operations for fixed $c>0$ and $a\ge0$, uniformly for integers $\ell\ge0$ and $0<\eta<1/2$.
For fixed $C$ and any $0<\delta,\beta<1/2$, there is an estimator $\widehat p^{\rm cl}$
satisfying $\Pr(|\widehat p^{\rm cl}-p|\le\delta)\ge1-\beta$ and using $\widetilde O(c\delta^{-2}\log(2/\beta))$
classical operations.
\end{proposition}

\begin{proof}
Use $L$ and $\eta_\ell$ from \eqref{eq:multilevel-budgets}. The tolerance
$\eta_\ell$ controls the numerical error in each sample of
$\widetilde D_\ell=\widetilde D_{\ell,\eta_\ell}$. The number $n_\ell$ of
independent samples controls the variance of their average.
For one classical estimate, fix $a_\ell=c2^\ell$ and
$S_L=\sum_{\ell=0}^L (2C_*2^{-\ell})\sqrt{a_\ell}
=2C_*\sqrt c\sum_{\ell=0}^L2^{-\ell/2}=O(C_*\sqrt c)$.
Using the standard sample allocation for classical multilevel Monte Carlo
\cite[Section~3.1, equations~(3.5)--(3.6)]{AnEtAl2021}, take
\begin{equation}\label{eq:multilevel-classical-allocation}
 n_\ell=\max\left\{1,
 \left\lceil128\delta^{-2}S_L\frac{2C_*2^{-\ell}}{\sqrt{a_\ell}}\right\rceil\right\}
\end{equation}
independent samples of $\widetilde D_\ell$ on level $\ell$, independently
across levels. Their sample means sum to an estimator with expectation $\widetilde p_L$
and variance at most $\sum_{\ell=0}^L4C_*^2 2^{-2\ell}/n_\ell\le\delta^2/128$.
By Chebyshev's inequality its sampling error is at most $\delta/4$ with
probability at least $7/8$. The bias $\delta/8$ and final rounding error
$\delta/16$ then give total error less than $\delta$. The number of operations, up to
logarithmic factors, is bounded by
\begin{equation}\label{eq:multilevel-classical-work}
 \sum_{\ell=0}^Ln_\ell a_\ell
 \le128\delta^{-2}S_L^2+2\sum_{\ell=0}^La_\ell
 =O(cC_*^2\delta^{-2}+c2^L).
\end{equation}
Since $2^L<32C_*/\delta$, this is $\widetilde O(c\delta^{-2})$
for fixed $C$. The median of $O(\log(2/\beta))$ independent repetitions
gives $\widehat p^{\rm cl}$ with the stated success probability
\cite[Lemma~2]{AnEtAl2021}.
\end{proof}

\subsection{Bounds for the SABR corrections}

We now verify the bounds for the SABR corrections in
\eqref{eq:sabr-corrections}. Constants depend only on the compact
parameter regime of Theorem~\ref{thm:published-sabr} and, for moment
bounds, on the exponent. They are uniform in $\rho\in[-1,1]$. For the volatility process
$(\sigma_t)_{0\le t\le\tau}$ in \eqref{eq:published-sabr}, set
$\sigma_*=\inf_{0\le t\le\tau}\sigma_t>0$.

Jacod and Protter establish the order-$h$ scale for left Riemann
sums of It\^o processes through a limit theorem for the normalized
error \cite[Theorem~6.1.2]{JacodProtter2012}. Here we need
finite-$h$ bounds in $L^p$ for the two volatility integrals in
\eqref{eq:sabr-quadrature} and a pathwise lower bound for $J$ and $J_h$.
Recall that $m$ is the conditional mean in \eqref{eq:sabr-mv} and
$m_h$ is its grid approximation in \eqref{eq:sabr-grid-parameters}.
The integral $J$ is defined in \eqref{eq:sabr-volatility-integrals},
and its left Riemann sum $J_h$ in \eqref{eq:sabr-quadrature}.

\begin{lemma} 
\label{lem:sabr-moments-quadrature}
For every finite $p\ge2$ there is a constant $C_p>0$ such that
\begin{equation}\label{eq:sabr-volatility-moments}
 \E\!\left[\left(\sup_{t\le\tau}\sigma_t\right)^p
                              +\sigma_*^{-p}\right]\le C_p,
\end{equation}
and for every grid step $h=\tau/N$ with $N=1,2,\ldots$,
\begin{equation}\label{eq:sabr-integral-error}
 \|m_h-m\|_p+\|J_h-J\|_p\le C_ph.
\end{equation}
Moreover,
\begin{equation}\label{eq:sabr-vfloor}
 \min(J,J_h)\ge\sigma_*^2\tau/3\qquad\text{almost surely}.
\end{equation}
\end{lemma}

\begin{proof}
Let $M=\sup_{0\le t\le\tau}|W_t|$ for $W$ in \eqref{tt}.
By the reflection principle, $\Pr(M>u)\le4e^{-u^2/(2\tau)}$ for $u>0$.
Integrating this tail gives $\E[e^{aM}]<\infty$ uniformly for bounded
$a,\tau>0$. From \eqref{eq:published-sabr} we get 
\[
 \sup_{t\le\tau}\sigma_t\le\sigma_0e^{\nu M},
 \qquad \sigma_*^{-1}\le\sigma_0^{-1}e^{\nu M+\nu^2\tau/2}.
\]
This proves \eqref{eq:sabr-volatility-moments}. Since $k(t)^2=(1-t/\tau)^2$
is decreasing on $[0,\tau]$, the left Riemann sum of $k^2$ on the grid in
\eqref{eq:sabr-quadrature} satisfies
\[
 h\sum_{j=0}^{N-1}k(t_j)^2\ge\int_0^\tau k(t)^2\,dt=\frac{\tau}{3}.
\]
Using $\sigma_t^2\ge\sigma_*^2$ in $J$ from
\eqref{eq:sabr-volatility-integrals} and in $J_h$ from
\eqref{eq:sabr-quadrature} gives \eqref{eq:sabr-vfloor}.

For $s\in[t_j,t_{j+1})$, let
$\vartheta_h(s)=t_{j+1}-s$, so that $0\le\vartheta_h(s)\le h$.
For an It\^o process $dU_t=a_tdt+b_tdW_t$, integrating
$U_t-U_{t_j}$ on each interval and applying stochastic Fubini gives
\begin{equation}\label{eq:quadrature-remainder}
 \int_0^\tau U_tdt-h\sum_{j=0}^{N-1}U_{t_j}
 =\int_0^\tau\vartheta_h(s)a_sds
       +\int_0^\tau\vartheta_h(s)b_sdW_s.
\end{equation}
For the two integrands in \eqref{eq:sabr-quadrature}, It\^o's formula gives
\begin{align*}
 d\sigma_t&=\nu\sigma_t\,dW_t,\\
 d(k(t)^2\sigma_t^2)
 &=\left(-\frac{2k(t)}\tau+\nu^2k(t)^2\right)\sigma_t^2\,dt
          +2\nu k(t)^2\sigma_t^2\,dW_t.
\end{align*}
The moment bounds give uniformly bounded $L^p$ norms for $a_s,b_s$
in both cases and justify the stochastic Fubini step.
Minkowski's and the Burkholder--Davis--Gundy inequalities applied to
\eqref{eq:quadrature-remainder} give
\[
 \left\|\int_0^\tau U_tdt-h\sum_{j=0}^{N-1}U_{t_j}\right\|_p
 \le h\int_0^\tau\|a_s\|_pds
    +B_ph\left(\int_0^\tau\|b_s\|_p^2ds\right)^{1/2}
 \le C_ph.
\]
These two applications give $\|I_h-I\|_p+\|J_h-J\|_p\le C_ph$.
Since $m_h-m=\rho(I_h-I)/(\nu\tau)$ by \eqref{eq:sabr-mv} and
\eqref{eq:sabr-grid-parameters}, this proves \eqref{eq:sabr-integral-error}.
\end{proof}

Kuklinski and Tyloo use conditional Gaussian pricing for discretely
monitored Asian calls under normal SABR
\cite[Section~V and Appendix~A]{KuklinskiTyloo2016}.
For continuously monitored Asian payoffs, Giles, Debrabant and R\"o{\ss}ler
derive an $O(h_\ell^2)$ correction variance for a Milstein approximation
\cite[Theorem~3.14]{GilesDebrabantRossler2019}. Here we use the left sums
in \eqref{eq:sabr-quadrature} to approximate the conditional payoff.
The next lemma gives its first-order $L^p$ error and the resulting
correction and price bias bounds, uniformly in $\rho\in[-1,1]$. Recall that $G$ was defined before \eqref{eq:sabr-conditional-price}.  

\begin{lemma}
\label{lem:sabr-conditional-corrections}
For every finite $p\ge2$, the grid steps $h=\tau/N$, $N=1,2,\ldots$,
satisfy
\begin{equation}\label{eq:sabr-payoff-error}
 \|G(m_h,v_h)-G(m,v)\|_p\le C_ph,
 \qquad \sup_{N\ge1}\|G(m_{\tau/N},v_{\tau/N})\|_p<\infty.
\end{equation}
Moreover, the corrections in \eqref{eq:sabr-corrections} satisfy $\|D_\ell\|_2\le C2^{-\ell}$ for $\ell\ge0$ and  the level-$L$ price $e^{-r\tau}\E[Y_L]$ differs from $P$ by at most $C h_L$.
\end{lemma}

\begin{proof}
For $s\ge0$ and a standard normal variable $\xi$, the function in
\eqref{eq:normal-call} satisfies $C_s(z)=\E[(z+s\xi)_+]$.
Using the inequality
$|a_+-b_+|\le|a-b|$, we obtain
\begin{equation}\label{eq:normal-call-lipschitz}
 |C_s(z)-C_t(w)|
 \le\E[|z-w+(s-t)\xi|]
 \le |z-w|+\sqrt{2/\pi}\,|s-t|, \quad  \textrm{for all }
  z,w\in\mathbb R,\quad s,t\ge0.
\end{equation}
By \eqref{eq:sabr-mv}, \eqref{eq:sabr-grid-parameters} and
\eqref{eq:sabr-vfloor},
\begin{equation}\label{eq:sabr-standard-deviation-error}
 |\sqrt{v_h}-\sqrt v|
 =\sqrt{1-\rho^2}\,\frac{|J_h-J|}{\sqrt{J_h}+\sqrt J}
 \le\frac{|J_h-J|}{2\sigma_*\sqrt{\tau/3}}.
\end{equation}
Apply H\"older's inequality to \eqref{eq:sabr-standard-deviation-error}
and use \eqref{eq:sabr-volatility-moments} and \eqref{eq:sabr-integral-error}
with exponent $2p$ to obtain
\begin{equation}\label{eq:sabr-standard-deviation-lp}
 \|\sqrt{v_h}-\sqrt v\|_p
 \le\frac{\|\sigma_*^{-1}\|_{2p}\|J_h-J\|_{2p}}
              {2\sqrt{\tau/3}}\le C_ph.
\end{equation}
Using $G(m,v)=C_{\sqrt v}(m-K)$, apply
\eqref{eq:normal-call-lipschitz} and the triangle inequality in $L^p$,
then the bounds in \eqref{eq:sabr-integral-error} and
\eqref{eq:sabr-standard-deviation-lp}, to obtain
\[
 \|G(m_h,v_h)-G(m,v)\|_p
 \le \|m_h-m\|_p+\sqrt{2/\pi}\,\|\sqrt{v_h}-\sqrt v\|_p
 \le C_ph.
\]
The bound includes $\rho=\pm1$, where both standard deviations vanish. To bound the payoff itself, let
$S=\sup_{t\le\tau}\sigma_t$. Since $I_h\le\tau S$ and $J_h\le\tau S^2$,
\eqref{eq:sabr-grid-parameters} and $C_s(z)\le |z|+s/\sqrt{2\pi}$
give $G(m_h,v_h)\le C(1+S)$. Lemma~\ref{lem:sabr-moments-quadrature}
now proves the uniform moment bound in \eqref{eq:sabr-payoff-error}.

From \eqref{eq:sabr-corrections} and \eqref{eq:sabr-payoff-error} we get
\[
 \|D_\ell\|_2\le\|Y_\ell-Y\|_2+\|Y_{\ell-1}-Y\|_2
 \le C(h_\ell+h_{\ell-1})=3C\tau\,2^{-\ell}, \quad \textrm{for all } \ell\ge1.
\]
At level zero, $D_0=Y_0=G(m_\tau,v_\tau)$ since $h_0=\tau$.
Taking $p=2$ in \eqref{eq:sabr-payoff-error} gives
\[
 \|D_0\|_2=\|G(m_\tau,v_\tau)\|_2
 \le \sup_{N\ge1}\|G(m_{\tau/N},v_{\tau/N})\|_2<\infty.
\]
Finally, the identities in \eqref{eq:sabr-conditional-price} and
\eqref{eq:sabr-level-payoff}, Cauchy--Schwarz, and the payoff error bound
\eqref{eq:sabr-payoff-error} give
\[
 |e^{-r\tau}\E[Y_L]-P|
 \le e^{-r\tau}\|Y_L-Y\|_2
 =e^{-r\tau}\|G(m_{h_L},v_{h_L})-G(m,v)\|_2
 \le C h_L. 
\]
\end{proof}

The following lemma constructs one finite-seed evaluation of the correction $D_\ell$.
The classical sampler draws independent fair bits and evaluates the
correction. The quantum circuit prepares a uniform superposition over
the same bit strings and evaluates the correction reversibly. Each
block of $b$ bits selects an interval of length $2^{-b}$ in $(0,1)$.
Applying the clipped inverse normal CDF to its midpoint gives a finite
approximation of a standard normal input. For the coupling, take the
bits to be the first $b$ binary digits of a uniform variable $U_j$ and
use $\Phi^{-1}(U_j)$ for the exact input.

\begin{lemma}\label{lem:sabr-finite-corrections}
For every $\ell\ge0$ and $0<\eta<1/2$, there is a finite approximation
$\widetilde D_{\ell,\eta}$ evaluated from independent fair bits and
coupled with $D_\ell$ so that
\begin{equation}\label{eq:sabr-surrogate}
 \|\widetilde D_{\ell,\eta}-D_\ell\|_2\le\eta.
\end{equation}
Drawing and evaluating one classical sample and performing one quantum
input operation each cost
\begin{equation}\label{eq:sabr-finite-evaluation-cost}
 O\!\left(2^\ell\operatorname{poly}\bigl(B_*+\ell+\log(1/\eta)\bigr)\right)
\end{equation}
classical operations and quantum gates, respectively. The same bound
holds for the qubits used by the reversible circuit.
\end{lemma}

\begin{proof}
Let $W$ be the Brownian motion driving the SABR volatility in
\eqref{eq:published-sabr}. Set $N=2^\ell$, $h=\tau/N$, and
\begin{equation}\label{eq:sabr-cutoffs}
 R=\sqrt{2\tau\log(8/\eta^8)},\qquad T_*=\sqrt{2\log(4N/\eta^8)}.
\end{equation}
At each $j=0,\ldots,N-1$, the finite sampler draws a fresh block of $b$
independent fair bits. If $A_j$ is the integer encoded by that block,
the sampler uses the midpoint $U_j^{(b)}=2^{-b}(A_j+1/2)$ to approximate
the Brownian increment by $\sqrt h\,q_{T_*}(U_j^{(b)})$, where
\begin{equation}\label{eq:sabr-clipped-quantile}
 q_{T_*}(u)=\min\{T_*,\max\{-T_*,\Phi^{-1}(u)\}\},
 \qquad 0<u<1.
\end{equation}

For the coupling, let $\xi_j=(W_{t_{j+1}}-W_{t_j})/\sqrt h$ be the
exact standard normal increments. The $U_j=\Phi(\xi_j)$ are
independent uniforms on $(0,1)$, so setting $A_j=\lfloor2^bU_j\rfloor$
gives the law of the sampled bit blocks. This pairs the exact increment
$\sqrt h\,\Phi^{-1}(U_j)$ with the finite increment computed from the
midpoint of the interval containing $U_j$. At $t_j$, the finite sampler
forms the partial sum $x_j=\sqrt h\sum_{i<j}q_{T_*}(U_i^{(b)})$ to
approximate $W_{t_j}$. With $R$ from \eqref{eq:sabr-cutoffs}, set
$\bar x_j=\min\{R,\max\{-R,x_j\}\}$ and use \eqref{eq:published-sabr} to
compute the volatility approximation
\[
 \widehat\sigma_{t_j}=\sigma_0\exp\!\bigl(\nu\bar x_j-\nu^2t_j/2\bigr).
\]
The left sums in \eqref{eq:sabr-quadrature} use
$\widehat\sigma_{t_j}$ and $k(t_j)^2\widehat\sigma_{t_j}^2$.
For $\ell\ge1$, the coarse payoff uses step $2h$ and left endpoints
$t_{2j}=2jh$ for $j=0,\ldots,N/2-1$, reusing the volatility at each of
those fine grid points.

First consider the correction $D_\ell^{\rm clip}$ from this construction
with $U_j$ in place of $U_j^{(b)}$. It agrees with $D_\ell$ outside the
event $E=\{\sup_{t\le\tau}|W_t|>R\}\cup\{\max_{j<N}|\xi_j|>T_*\}$.
The reflection principle and the normal tail bound give
$\Pr(E)\le4e^{-R^2/(2\tau)}+2Ne^{-T_*^2/2}=\eta^8$.
The clipped volatility is at most $\sigma_0e^{\nu R}$, so the payoff
bound in the proof of Lemma~\ref{lem:sabr-conditional-corrections}
gives $|D_\ell^{\rm clip}|\le Ce^{cR}$. By the fourth moment bound in
\eqref{eq:sabr-payoff-error} and H\"older's inequality,
\begin{equation}\label{eq:sabr-clipping-error}
 \|D_\ell-D_\ell^{\rm clip}\|_2
 \le \|D_\ell\|_4\Pr(E)^{1/4}+Ce^{cR}\Pr(E)^{1/2}
 \le C(\eta^2+e^{cR}\eta^4)=O(\eta).
\end{equation}

Next replace $U_j$ by $U_j^{(b)}$. The function in
\eqref{eq:sabr-clipped-quantile} has Lipschitz constant $L_q=1/\phi(T_*)=O(N\eta^{-8})$. Let $\bar x_j^{\rm clip}$
be the projection of $\sqrt h\sum_{i<j}q_{T_*}(U_i)$ onto $[-R,R]$.
Since projection is $1$-Lipschitz and $|U_i^{(b)}-U_i|\le2^{-b}$,
\[
 |\bar x_j-\bar x_j^{\rm clip}|
 \le \sqrt h\sum_{i<j}\bigl|q_{T_*}(U_i^{(b)})-q_{T_*}(U_i)\bigr|
 \le j\sqrt h\,L_q2^{-b}
 \le N\sqrt h\,L_q2^{-b}.
\]
Define $e_b=N\sqrt h\,L_q2^{-b}$. By \eqref{eq:published-sabr}, the
volatility and its square have derivatives with respect to the path
value bounded on $[-R,R]$ by $\nu\sigma_0e^{\nu R}$ and
$2\nu\sigma_0^2e^{2\nu R}$, respectively. For each grid step $g$ used
in the correction ($h$, and also $2h$ if $\ell\ge1$), write
$(m_g^{(b)},v_g^{(b)})$ and $(m_g^{\rm clip},v_g^{\rm clip})$
for the parameters computed with $U_j^{(b)}$ and $U_j$, respectively.
Since the grid step times the number of terms is $\tau$ and
$0\le k(t)\le1$, \eqref{eq:sabr-quadrature} and
\eqref{eq:sabr-grid-parameters} give
\[
 |m_g^{(b)}-m_g^{\rm clip}|
 \le |\rho|\sigma_0e^{\nu R}e_b,\qquad
 |v_g^{(b)}-v_g^{\rm clip}|
 \le 2\tau\nu(1-\rho^2)\sigma_0^2e^{2\nu R}e_b.
\]
Using $|\sqrt x-\sqrt y|\le\sqrt{|x-y|}$ for $x,y\ge0$ in
\eqref{eq:normal-call-lipschitz}, we obtain
\[
 \big|G(m_g^{(b)},v_g^{(b)})-G(m_g^{\rm clip},v_g^{\rm clip})\big|
 \le C e^{\nu R}\big(e_b+\sqrt{e_b}\big).
\]
By \eqref{eq:sabr-corrections}, the change in the correction is at
most twice this bound, since it involves at most two grid payoffs.
Now $e_b\le C N^2\eta^{-8}2^{-b}$ by the bound on $L_q$ and
$h\le\tau$, and $e^{\nu R}\le C\eta^{-1}$ by
\eqref{eq:sabr-cutoffs}. Hence the change in the correction is at
most $C N^2\eta^{-9}2^{-b/2}$. Thus $b=O(\log(N/\eta))$ bits per
increment suffice for error $O(\eta)$.

Choose the number $q$ of working bits as
\begin{equation}\label{eq:sabr-working-precision}
 q=\left\lceil C\bigl(B_*+\log(N/\eta)\bigr)\right\rceil
\end{equation}
for a sufficiently large constant $C$. Standard multiple-precision arithmetic, with bisection for the
clipped quantile and normal-tail bounds for the payoff, evaluates both
in $\operatorname{poly}(q)$ bit operations
\cite[Sections~3.5, 4.2.5 and~4.4--4.5]{BrentZimmermann2010};
when $\sqrt v$ is below the required absolute tolerance, we use
$C_0(m-K)$, justified by \eqref{eq:normal-call-lipschitz}.
On the clipped paths, rounding in \eqref{eq:sabr-quadrature}--\eqref{eq:sabr-grid-parameters}
changes each grid mean and variance by at most $\operatorname{poly}(N/\eta)2^{-q}\le\eta^2$
by the choice of $C$ in \eqref{eq:sabr-working-precision}. Since $|\sqrt{x_+}-\sqrt y|\le\sqrt{|x-y|}$
for $y\ge0$, the payoff bound \eqref{eq:normal-call-lipschitz} then gives an error
of at most $\eta^2+\sqrt{2/\pi}\,\eta$ per payoff before final rounding.
Adding final rounding to accuracy $\eta$ per payoff, the seed error and the clipping
bound \eqref{eq:sabr-clipping-error} gives total $L^2$ error at most
$C_0\eta$, for a fixed constant $C_0\ge1$ depending only on the
parameter regime. Running the construction with internal tolerance
$\eta/C_0$ proves \eqref{eq:sabr-surrogate} without changing the
stated cost order.
Drawing $Nb$ fair bits and evaluating the $O(N)$ grid terms costs
$O(N\operatorname{poly}(q))$ bit operations per sample. Substituting
$N=2^\ell$ and the precision in \eqref{eq:sabr-working-precision}
gives the classical cost bound \eqref{eq:sabr-finite-evaluation-cost}.

For quantum evaluation, a Hadamard gate on each seed qubit
prepares an equal superposition of all $Nb$-bit seeds. The circuit
reversibly computes $\widetilde D_{\ell,\eta}$, the finite approximation
to the correction $D_\ell$ defined in \eqref{eq:sabr-corrections},
with $L^2$ error bounded by \eqref{eq:sabr-surrogate}. Following
Bennett \cite[pp.~525--527]{Bennett1973}, it copies the result into
an output register and reverses the arithmetic to clear the intermediate
registers. Each elementary Boolean gate requires only a constant number
of reversible gates and auxiliary qubits
\cite[pp.~158--159]{NielsenChuang2010}, so the circuit uses
$O(N\operatorname{poly}(q))$ gates and qubits. Inverses,
controlled evaluations and zero-state reflections have the same
cost bound. Comparisons and interval rotations act on the stored
payoff value with polynomial cost in its precision.
Substituting $N=2^\ell$ and \eqref{eq:sabr-working-precision} into
$O(N\operatorname{poly}(q))$ gives \eqref{eq:sabr-finite-evaluation-cost}.
\end{proof}

\subsection{Proof of Theorem~\ref{thm:published-sabr}}
\label{sec:sabr-theorem-proof}

\begin{proof}
Set $p=\E[Y]$, so $P=e^{-r\tau}p$ by \eqref{eq:sabr-conditional-price}.
Lemma~\ref{lem:sabr-conditional-corrections} verifies
\eqref{eq:multilevel-corrections} for the corrections in
\eqref{eq:sabr-corrections}, including convergence of $\E[Y_\ell]$ to $p$.
Lemma~\ref{lem:sabr-finite-corrections} supplies the approximation
\eqref{eq:multilevel-surrogate}, with the per-use cost in
\eqref{eq:sabr-finite-evaluation-cost}
for both the quantum input operations and classical sample evaluation.
These bounds are uniform over the parameter regime of the theorem.
Propositions~\ref{prop:multilevel-quantum} and~\ref{prop:multilevel-classical}
give quantum and classical algorithms, respectively, for estimating $p$.
With $\delta=\eps/4$, each algorithm returns an estimate $\widehat p$
satisfying $\Pr(|\widehat p-p|\le\eps/4)\ge 1-\beta$.

With $\delta=\eps/4$, \eqref{eq:multilevel-surrogate} and
\eqref{eq:multilevel-budgets} give $\|\widetilde D_\ell-D_\ell\|_2
\le\eta_\ell\le\eps/(64(L+1))$ for $0\le\ell\le L$, so the total bias
from approximating these corrections is at most $\eps/64$ by
\eqref{eq:multilevel-surrogate-moments}. The two propositions give the respective costs
\[
 \widetilde O\!\left(\frac{\operatorname{poly}(B_*)\log(2/\beta)}{\eps}\right)
 \;\text{quantum gates},\quad
 \widetilde O\!\left(\frac{\operatorname{poly}(B_*)\log(2/\beta)}{\eps^2}\right)
 \;\text{classical operations}.
\]

Equation~\eqref{eq:multilevel-quantum-work} bounds the number of gates
in one run before substituting the SABR parameters.
With $\delta=\eps/4$, \eqref{eq:multilevel-budgets} gives $L=O(\log(1/\eps))$.
Since $C_*$ is fixed and $c$ is polynomial in $B_*$, this gives
$\widetilde O(\operatorname{poly}(B_*)\eps^{-1})$ gates per run.
Since each gate acts on a constant number of qubits, the same bound
holds for the peak qubit count.
The independent repetitions in Proposition~\ref{prop:multilevel-quantum}
reuse the same qubits.
 \end{proof}

\section*{Acknowledgements}
The author would like to thank Tom Lollier for discussions that motivated this work.

\section*{Declarations}
\paragraph{Conflict of interest.} The author declares no conflicts of interest.

\paragraph{Data availability.} Data sharing is not applicable to this article as no datasets were generated or analysed in this theoretical study.

\paragraph{Use of artificial intelligence.} AI tools were not used to derive the results of this paper. ChatGPT 6.2 was used for proofreading and final language editing. The author takes full responsibility for the accuracy and integrity of the manuscript.

\bibliographystyle{abbrvnat}
\bibliography{references}
\end{document}